\documentclass[lettersize,journal]{IEEEtran}
\IEEEoverridecommandlockouts
\def\BibTeX{{\rm B\kern-.05em{\sc i\kern-.025em b}\kern-.08em
    T\kern-.1667em\lower.7ex\hbox{E}\kern-.125emX}}
\ifCLASSINFOpdf
\fi
\usepackage{verbatim}
\usepackage{algorithm}
\usepackage{graphicx}
\usepackage{cite}
\usepackage{bm}
\usepackage{amssymb,amsfonts}
\usepackage{algorithmicx}
\usepackage[noend]{algpseudocode}
\usepackage{setspace}
\usepackage{float}
\usepackage{subfigure}
\usepackage{epstopdf}
\usepackage{amsthm}
\newtheorem{lemma}{Lemma}

\newtheorem{theorem}{Theorem}

\usepackage{stfloats}
\usepackage{enumerate}
\usepackage{multirow}
\usepackage{latexsym}
\usepackage{multicol,lipsum}
\usepackage{cuted} 

\usepackage{tikz}
\usepackage{textcomp}
\usepackage{xcolor}
\usepackage{cancel}
\usepackage[multiple]{footmisc}

\usepackage[cmex10]{amsmath}
\usepackage[cmex10]{mathtools}

\algdef{SE}[DOWHILE]{Do}{doWhile}{\algorithmicdo}[1]{\algorithmicwhile\ #1}%
\allowdisplaybreaks
\makeatletter 
\def\@eqnnum{{\normalsize \normalcolor (\theequation)}} 

\makeatother 
\begin{document}
%\bstctlcite{BSTcontrol}
\title{Robust Pinching Antenna-Assisted ISAC for 3D Extended Target Sensing\thanks{This article was presented in part at the 20th Int. Symp. Wireless Commun. Syst. (ISWCS)~\cite{ConfISAC}.}
\thanks{The authors are with the School of Electrical Engineering and Telecommunications, University of New South Wales, Sydney, NSW 2052, Australia. %(e-mails: ruotong.zhao@student.unsw.edu.au, \{shaokang.hu, yijia.zhang6, w.k.ng\}@unsw.edu.au).
}}
\author{Ruotong Zhao,~\IEEEmembership{Graduate Student Member,~IEEE}, Shaokang Hu,~\IEEEmembership{Member,~IEEE},\\
Yijia Zhang,~\IEEEmembership{Graduate Student Member,~IEEE}, and Derrick Wing Kwan Ng,~\IEEEmembership{Fellow,~IEEE}\vspace{-1em}
}

\maketitle

\begin{abstract}
In this paper, we investigate a mode-selectable pinching antenna (PA)-assisted integrated sensing and communication (ISAC) system for three-dimensional extended-target (ET) sensing, where each dielectric waveguide operates in either downlink transmission or echo-reception mode. To characterize the ET geometry, we adopt a parametric surface-based target model and derive a hybrid Bayesian Cram\'er--Rao bound (HBCRB) that jointly accounts for the deterministic target pose, the partially known surface parameters, and the random subsection-wise target reflectivities. To account for mechanical PA-positioning errors that perturb the sensing geometric structure, we retain the sensing uncertainty in its geometric form and derive a closed-form upper bound on the resulting communication channel error. Building on these results, we formulate a robust joint design problem to determine the waveguide modes, transmit beamforming, sensing covariance matrix, and nominal PA positions that minimize the worst-case weighted HBCRB subject to robust communication quality-of-service constraints. The highly nonconvex design problem is efficiently addressed via a low-complexity penalty dual decomposition (PDD)-based algorithm that capitalizes on block successive upper-bound minimization, majorization--minimization, the S-procedure, and semidefinite relaxation. Simulation results demonstrate that the proposed design substantially outperforms conventional PA systems and distributed antenna systems. In particular, (i) echo strength plays a more prominent role when prior knowledge of the ET surface is limited, whereas angular diversity becomes increasingly beneficial as the surface prior strengthens, and (ii) adaptive waveguide-mode selection and PA positioning jointly improve ET parameter estimation by reducing bistatic propagation loss and establishing complementary transmit-receive viewing angles.
\end{abstract}


\vspace{-1em}
%\newpage
\section{Introduction}

Integrated sensing and communication (ISAC) enables the simultaneous provision of sensing and communication functionalities within a unified transceiver architecture, substantially improving spectral efficiency and reducing deployment costs~\cite{xu2022robust}. However, practical sensing performance is highly sensitive to transmit-target-receive propagation geometry, blockages, and severe round-trip path loss~\cite{liu2021cramer}, which motivates flexible-antenna architectures capable of dynamically reshaping the effective channel for reliable communication and accurate sensing~\cite{mao2025multi}.
Unlike fluid and movable antennas, which typically exploit wavelength-scale repositioning~\cite{wu2023movable}, pinching antennas (PAs) can be repositioned over meter-scale distances along dielectric waveguides, providing additional spatial DoFs to reduce path loss and improve link quality~\cite{ding2024flexible}. Thus, PA systems (PASS) are particularly appealing for geometry-dependent sensing involving round-trip propagation in ISAC systems, and their near-field operation regime generally yields richer spatial signatures for efficient high-resolution sensing and joint range-and-angle estimation~\cite{hu2026spatially}.

Recent studies have explored PASS-assisted ISAC through various practical perspectives. For example, \cite{11197530} investigated a dedicated transmit/receive waveguide architecture together with a PA-based beamforming design to effectively enhance target illumination while guaranteeing communication quality-of-service (QoS) requirements. Furthermore, joint PA-position and transmit-power optimization was studied in \cite{qin2025joint} to improve the downlink rate subject to sensing-performance constraints, whereas \cite{mao2025multi} extended PASS-assisted ISAC to dedicated multi-waveguide architectures to facilitate the exploitation of additional spatial degrees of freedom (DoFs). Moreover, \cite{li2025pinching} proposed a Cramér–Rao bound (CRB)-driven design to improve target localization accuracy and \cite{guo2025learning} investigated segmented-waveguide PASS architectures to improve the adaptability of drone-oriented ISAC networks in dynamic propagation environments. More recently, adaptive waveguide-mode selection between transmission and reception was introduced in~\cite{ConfISAC} to optimize the received round-trip sensing signal-to-noise ratio (SNR), thereby enabling more flexible utilization of waveguide resources and exploiting the spatial DoFs offered by PASS.

Despite the encouraging progress discussed above, several fundamental challenges in PA-assisted ISAC remain largely unexplored. First, most existing PASS-assisted ISAC designs assume ideal PA positioning and fixed sensing-receiver configurations that are either co-located with the base station (BS) or confined to pre-assigned receive waveguides, e.g.,~\cite{11197530,qin2025joint,mao2025multi,li2025pinching,guo2025learning}, which limits the flexibility of the sensing geometry and underutilizes the scarce waveguide resources. Although~\cite{ConfISAC} introduced flexible transceiver positioning and waveguide-mode selection, it still neglects inevitable PA-positioning errors caused by finite mechanical resolution and actuation inaccuracies. In particular, since PA locations jointly determine the end-to-end path loss, phase response, and transmit-target-receive viewing angles, even small positioning errors can perturb the communication channels and sensing response, potentially degrading system performance. Second, most existing PASS-assisted ISAC studies predominantly rely on the point-target assumption \cite{11197530,qin2025joint,mao2025multi,li2025pinching,guo2025learning, ConfISAC}. While this assumption is typically adequate when the target's spatial extent is negligible relative to the sensing resolution, it becomes increasingly less accurate for high-resolution millimeter-wave (mmWave) sensing systems, where spatially separated scattering regions of an extended target (ET) may become resolvable~\cite{liu2026extended}. Consequently, neglecting the target extent and PA-positioning imperfections may lead to severe model mismatch and overly optimistic sensing performance, thereby potentially compromising the robustness of resource allocation strategies.

To address the above limitations, an appropriate ET model is required to balance physical fidelity and algorithmic tractability. Indeed, the radar literature has developed various ET modeling approaches, including electromagnetic (EM)-based representations \cite{gradoni2026electromagnetic} and shape-parameterized descriptions \cite{daniyan2018bayesian}. However, these high-fidelity models are primarily intended for detailed target imaging and shape reconstruction, and their inherent high-dimensional parameterizations can impose prohibitive computational complexity when performing ISAC resource allocation. As a compromise, a geometric ET model with contour-based reflections was proposed in \cite{wang2024cramer} and later extended to three-dimensional (3D) surface-based sensing in \cite{wang20263d}.
Beyond target modeling, an appropriate sensing performance metric is required to effectively characterize the estimation accuracy of the target parameters while accounting for their associated uncertainties. In this regard, for contour-based ET sensing~\cite{garcia2022cramer}, hybrid CRBs have been derived for 2D radar applications, providing the theoretical foundation for CRB-driven beamforming for 2D and 3D ET-ISAC systems in \cite{wang2024cramer, wang20263d}. However, these deterministic frameworks neglect the randomness of the scattering coefficients and assume distant targets. Furthermore, \cite{liu2025joint} proposed a BCRB minimization approach, but it relies on overly simplified angular-spread models that preclude explicit contour characterization. More recently, \cite{liu2026extended} derived a hybrid Bayesian Cram\'er--Rao bound (HBCRB) for a parametric target model that decouples nonlinear geometric parameters from linear random radar cross section (RCS) coefficients, which enter the sensing observation model linearly.
Nevertheless, these studies rely on far-field, fixed-view observation models and thus cannot exploit the reconfigurable spatial DoFs, multi-view diversity, and practical near-field propagation characteristics enabled by PASS, whose reconfigurable PAs create diverse illumination and observation angles for accurate contour-aware ET estimation \cite{garcia2022cramer}. Although conventional cooperative multi-BS deployments and distributed multiple-input multiple-output (MIMO) radars offer similar spatial diversity, they rely on multiple transceiver nodes and incur considerable hardware costs, synchronization overhead, and coordination complexity \cite{gu2026cooperative}. In contrast, PASS provides a hardware-efficient solution for realizing multi-view ET sensing by adaptively controlling PA positions.

Although PASS-assisted ISAC is promising, its highly reconfigurable sensing geometry poses unique challenges: the sensing performance bound is coupled to waveguide mode selection through the receive-side whitening operator and sensitive to mechanical PA-position perturbations. More importantly, PA-positioning errors alter the viewing angles, bistatic phase gradients, angular scattering weights, and pose-contour coupling, thereby affecting the structure and conditioning of the Fisher information matrix (FIM), rather than merely perturbing the amplitude/phase of a single channel vector. 
Consequently, the sensing uncertainty must be retained in its full geometric form~\cite{gradoni2026electromagnetic}, whereas existing PASS-ISAC designs, e.g.,~\cite{ConfISAC,guo2025learning,11197530,qin2025joint,li2025pinching}, assume perfect PA positioning or treat PA-position errors as generic channel perturbations, thus failing to guarantee robust ET sensing.
To address these challenges, the main contributions are summarized as follows:
\begin{itemize}
\item We propose a PASS-assisted ISAC framework for 3D ET sensing, in which each waveguide can be adaptively configured to operate in either downlink transmission mode or radar echo-reception mode. The proposed architecture flexibly allocates the scarce waveguide resources between communication and sensing and exploits the reconfigurable transmit/receive PA pairs to create diverse observation angles for ET sensing. We further derive an HBCRB that is tailored to the considered PASS architecture, which jointly accounts for the deterministic ET pose parameters, the partially known surface parameters, the random subsection-wise reflectivities, and the mode-dependent multi-view sensing geometry. %The derived bound includes the 2D contour-based and point-target models as special cases.
\item Based on the derived HBCRB, we formulate a robust joint design problem that optimizes the waveguide modes, communication beamforming, sensing covariance matrix, and nominal PA positions to minimize the worst-case weighted HBCRB under practical QoS and PA-position uncertainty constraints. This formulation captures the interplay among mechanical positioning errors, multi-view sensing accuracy, and communication performance.
\item The resulting optimization problem is highly nonconvex, as each PA position jointly determines the propagation gain, phase shifts, sensing responses, and their sensitivities to positioning uncertainties. To tackle this coupling, we develop a penalty dual decomposition (PDD)-based algorithm, where the coupling constraints are handled via an augmented Lagrangian (AL) and block successive upper-bound minimization (BSUM) in the inner loop to iteratively update the waveguide-mode/transmit-covariance, auxiliary-response, and PA-position blocks, leveraging majorization–minimization (MM), the S-procedure, and semidefinite relaxation (SDR), yielding a high-quality suboptimal solution.
\item Simulation results reveal that the proposed mode-selection PASS design achieves substantial performance gains over conventional PASS and distributed antenna systems, especially under limited resources. The results further unveil the fundamental trade-off between communication QoS and sensing accuracy, highlighting the greater benefit of illumination power under weak surface priors and the increasing importance of angular diversity when sufficient power and prior information are available.
\end{itemize}
\vspace{-0.2em}
\textbf{Notation:} 
Boldface uppercase and lowercase letters denote matrices and vectors, respectively. For a square matrix $\textbf{A}$, $\textbf{A}^\top$, $\textbf{A}^H$, $\text{Tr}(\textbf{A})$, and $\text{Rank}(\textbf{A})$ denote its transpose, Hermitian transpose, trace, and rank, respectively. 
%$\textbf{A} \bm{\succeq 0}$ indicate that $\textbf{A}$ is a positive semi-definite matrix. 
The operator $\mathrm{diag}(\textbf{a})$ constructs a diagonal matrix from the vector $\textbf{a}$, while $\mathrm{Diag}(\textbf{A})$ returns a vector containing the diagonal entries of $\textbf{A}$, and the real-vectorization operation provides $\text{vec}_{\mathbb{R}}(\textbf{A}) = [\text{vec}(\Re\{\textbf{A}\})^\top, \text{vec}(\Im\{\textbf{A}\})^\top]^\top$ and the realification operator $\mathcal{R}(\textbf{A}) = \bigl[\begin{smallmatrix} \Re\{\textbf{A}\} & -\Im\{\textbf{A}\} \\ \Im\{\textbf{A}\} & \Re\{\textbf{A}\} \end{smallmatrix}\bigl]$.
Furthermore, $\textbf{I}_N$, $\emptyset$,  $\mathbb{C}^{N \times M}$ ($\mathbb{R}^{N \times M}$), and $\mathbb{H}^{N}$ denote the $N \times N$ identity matrix, the empty set, the spaces of $N \times M$ complex (real), and $N \times N$ Hermitian matrices, respectively. The largest eigenvalue of $\textbf{A}$ and its associated eigenvector are $\lambda_{\rm max}\hspace{-1mm}\left(\hspace{-0.2mm}\textbf{A}\hspace{-0.2mm}\right)$ and $\bm{\lambda}_{\rm max}\hspace{-1mm}\left(\hspace{-0.2mm}\textbf{A}\hspace{-0.2mm}\right)$, respectively. Moreover, atan2($y, x$) and $\max (\cdot)$ represent the four-quadrant arctangent function and max operator, respectively.  We utilize $|\cdot|$, $\mathbb{E}\{\cdot\}$, $\textbf{1}$, $j = \sqrt{-1}$,  $\Re(a)$, and $\Im(a)$ to represent the absolute value, statistical expectation, the all-ones vector, the imaginary unit, and the real part, and imaginary part of the complex number $a$, respectively. Let $\text{hvec} \hspace{-0.5mm}:\hspace{-0.5mm}\mathbb H^N\rightarrow\mathbb R^{N^2}$ denote an isometric real vectorization satisfying $\operatorname{hvec}(\mathbf X)^{\top}\operatorname{hvec}(\mathbf Y) =\Re\{\operatorname{Tr}(\mathbf X^H\mathbf Y)\}, \mathbf X,\mathbf Y\in\mathbb H^N$ and $\operatorname{Herm}(\mathbf X)\triangleq(\mathbf X+\mathbf X^H)/2$. The symbols $\doteq$, $\frac{\partial f(x)}{\partial x}$, and $\odot$ denote equality up to parameter-independent additive constants, partial differentiation with respect to $x$, and the Hadamard product, respectively. $\mathcal{CN}(\mu,\sigma^2)$ and $\mathcal{N}(\bm{\mu},\mathbf{C})$ denote the circularly symmetric complex Gaussian (CSCG) distribution with mean $\mu$ and variance $\sigma^2$ and the real Gaussian distribution with mean vector $\bm{\mu}$ and covariance matrix $\mathbf{C}$, respectively, and $\sim$ stands for ``distributed as''.

\section{System Model}\label{sec:System}
As illustrated in Fig.~1, we consider a PA-assisted ISAC system comprising a dual-function BS located at a height of $d$ meters above the ground and feeding $N$ dielectric waveguides each of length $L$ meters. Each waveguide operates in either transmission mode or reception mode. Specifically, the binary mode-selection vector $\bm{\tau}\triangleq[\tau_1,\ldots,\tau_N]^{\top}$, $\tau_n\in\{0,1\}$, $\forall n \in \mathcal{N} \triangleq \{1, ..., N\}$, defines the transmitting
waveguide (TWG) and receiving waveguide (RWG) index
sets $\mathcal{N}_{\rm t}\triangleq\{n\in\mathcal{N}\mid \tau_n=1\}$ and  $\mathcal{N}_{\rm r}\triangleq\{n\in\mathcal{N}\mid \tau_n=0\}$, respectively, satisfying $\mathcal{N}_{\rm t}\cup\mathcal{N}_{\rm r}=\mathcal{N}$ and $\mathcal{N}_{\rm t}\cap\mathcal{N}_{\rm r}=\emptyset$. The corresponding diagonal selection matrices are $\textbf{T}_{\rm Tx}^{\rm D}\triangleq\text{diag}(\bm{\tau})$ and $\textbf{T}_{\rm Rx}^{\rm D}\triangleq \text{diag}(1-\tau_1, ..., 1-\tau_N)$, respectively. The BS simultaneously serves $K$ single-antenna downlink users, $\mathcal{K} \triangleq \{1, ..., K\}$, and performs radar sensing toward a single\footnote{For tractability and presentation clarity, we restrict our attention to a single stationary ET~\cite{wang2024cramer,wang20263d}. This setting is sufficient to capture the fundamental interplay between geometry-aware sensing and communication. %Moreover, a multi-target extension would additionally require echo superposition modeling, target association, and a substantially larger HBCRB parameter vector, which is beyond the scope of this paper and will be investigated in future work.
} stationary 3D ground-based ET~\cite{wang2024cramer, liu2026extended} under a narrowband LoS propagation model~\cite{mao2025multi}, requiring $K \leq \textbf{1}^{\top}\bm{\tau} \leq N-1$.
For notational compactness, all per-waveguide quantities are indexed by $\forall n \in \mathcal{N}$, regardless of the selected operating mode.

\begin{figure}[t]
\centerline{\includegraphics[width=2.6in]{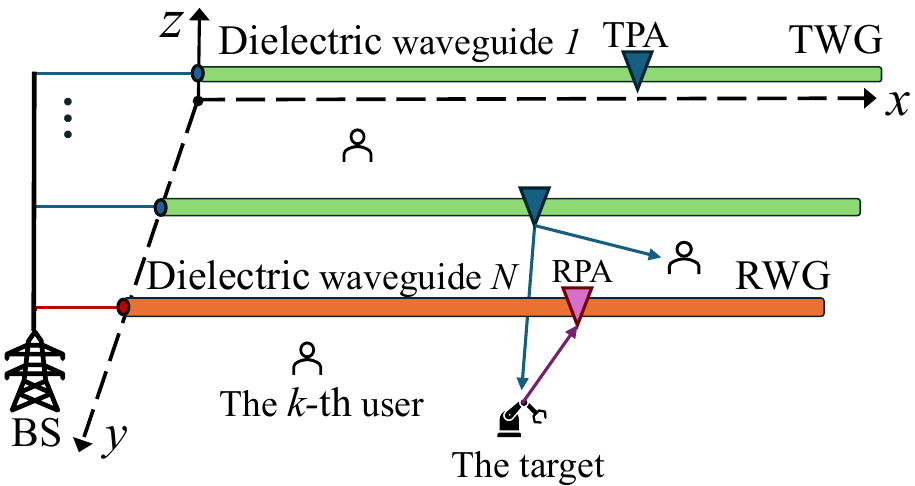}}
\vspace{-0.9em}
\caption{The proposed PASS-ISAC system with multiple users and a 3D ET.}
\vspace{-1.2em}
\label{fig:SYSTEM}
\end{figure}
We assume that each waveguide accommodates at most one active PA operating as either a transmitting PA (TPA) or a receiving PA (RPA)\footnote{We activate one TPA per TWG, since radiated-power allocation among multiple TPAs is beyond the scope of this work, although extending the model to multiple TPAs is straightforward~\cite{conference,blockage}. In contrast, one RPA per RWG is necessary, since multiple RPAs induce intra-waveguide re-radiation coupling and render the receive model intractable~\cite{guo2025learning}.}, depending on the optimized waveguide mode. 
Finite mechanical positioning
resolution and actuation inaccuracies~\cite{wu2025globally, ding2024flexible} yield the
actual TPA and RPA locations
\begin{equation}\label{eq: uncertainty}
x_{n}^{\mathrm{TPA}} = \hat{x}_{n}^{\mathrm{TPA}} \hspace{-0.4mm}+\hspace{-0.3mm} \triangle x_{n}^{\mathrm{TPA}}, \forall n, \
x_{n}^{\mathrm{RPA}} \hspace{-0.6mm}=\hspace{-0.6mm} \hat{x}_{n}^{\mathrm{RPA}} \hspace{-0.4mm}+\hspace{-0.3mm} \triangle x_{n}^{\mathrm{RPA}}\hspace{-0.4mm}, \forall n,
\end{equation}
where hatted variables denote the nominal PA positions, while $\triangle x_n^{\rm TPA}$ and $\triangle x_n^{\rm RPA}$ are the corresponding PA-position errors. Collecting these perturbations into $\bm\Psi\in\mathbb R^{2N}$ yields the set $\mathcal{U} = \{\bm{\Psi}| |\triangle x_{n}^{\mathrm{TPA}}| \leq \xi_n^{\rm Tx},\forall n,  |\triangle x_{n}^{\mathrm{RPA}}| \leq \xi_n^{\rm Rx}, \forall n\}$, where the known parameters $\xi_n^{\rm Tx}, \xi_n^{\rm Rx} > 0$ specify the mechanical PA positioning errors~\cite{LU2026}.
In 3D Cartesian coordinates, the feed point of the $n$-th waveguide is $\psi_n^{\mathrm{FP}}=[0,D_n,d]^\top$, where $D_n$ is its $y$-coordinate, and the actual PA positions are
\begin{equation}
\bm{\psi}_{n}^{\mathrm{TPA}}= [x_{n}^{\mathrm{TPA}},D_n,d]^\top, \ 
\bm{\psi}_n^{\mathrm{RPA}}= [x_n^{\mathrm{RPA}},D_n,d]^\top.
\end{equation}
%For each waveguide, only the PA corresponding to operating mode selected by $\tau_n$ is activated.
%To characterize the performance upper bound, we neglect the intra-waveguide power attenuation and adopt a quasi-static channel model~\cite{guo2025learning}. 
To characterize the performance upper bound, we adopt quasi-static channel and neglect intra-waveguide attenuation~\cite{guo2025learning}.

\subsection{Communication and Signal Model}
The downlink near-field spherical-wave wireless channel coefficient~\cite{ding2024flexible} between the PA on the $n$-th waveguide and the $k$-th user with $\phi_k = [x_k, y_k, 0]^\top$ denoting its position, and the corresponding in-waveguide phase-shift coefficient, are~\cite{conference}:
\begin{align}\label{eq:channel_user}
\bar{h}_{n,k}^{\rm Tx}
= \tfrac{\eta^{1/2} e^{-j\frac{2\pi}{\lambda}\|\bm{\phi}_k-\bm{\psi}^{\rm TPA}_{n}\|}} {\|\bm{\phi}_k-\bm{\psi}^{\rm TPA}_{n}\|}, \ 
\tilde{h}_{n}^{\rm Tx} \hspace{-1mm}=\hspace{-0.8mm} e^{-j\frac{2\pi}{\lambda_g}\hspace{-0.5mm}\left\|\hspace{-0.4mm}\bm{\psi}_n^{\rm{FP}} \hspace{-0.8mm}-\hspace{-0.2mm} \bm{\psi}_{n}^{\rm TPA}\hspace{-0.6mm}\right\|}, \hspace{0.2mm} 
\end{align}
respectively, where 
$\eta = \tfrac{c^2}{16\pi^2f_c^2}$ and $\lambda_g = \frac{\lambda}{\eta_{\text{eff}}}$, with $c, f_c$, $\lambda$, and $\eta_{\text{eff}} > 1$ representing the speed of light, carrier frequency, free-space wavelength, and effective refractive index of the dielectric waveguide~\cite{hu2025}, respectively. 
Accordingly, the equivalent downlink channel of the $k$-th user is $\mathbf h_k=[h_{1,k},\ldots,h_{N,k}]^\top$ with $h_{n,k}=(\bar h^{\rm Tx}_{n,k}\tilde h^{\rm Tx}_n)^*$. %whose dependence on $\bm\Psi$ in (1) is omitted for brevity.

The transmit signal and its covariance matrix are
$\textbf{s}=\textbf{c} + \sum_{k\in\mathcal K}\textbf{w}_k s_k \in\mathbb C^{N\times 1}$ and $\textbf R_x=\mathbb E[\textbf s\textbf s^H] =\sum_{k\in\mathcal K}\textbf w_k\textbf w_k^H+\textbf R_s$, respectively,
where $\mathbb E\{|s_k|^2\}=1$, $\mathbb E\{s_j^*s_k\}=0$, $\forall j\neq k$, $\textbf w_k=[w_{k,1},\ldots,w_{k,N}]^T\in \mathbb C^{N\times 1}$ is the beamforming vector, and the independent sensing signal $\textbf c\in\mathbb C^{N\times 1}$ has covariance $\textbf R_s=\mathbb E[\textbf c\textbf c^H]$. 
Hence, the received signal\footnote{Since the dedicated sensing waveform is known a priori, we assume that its interference at the users can be perfectly canceled via successive interference cancellation (SIC), as commonly adopted, e.g.,~\cite{wang2022noma,song2024cramer}.} 
at the $k$-th user, $\forall k$, and its achievable data rate in bits/s/Hz, respectively, are
\begin{align}
r_k &= \textbf{h}_{k}^H\textbf{w}_k s_k + \sum\nolimits_{j \neq k} \textbf{h}_{k}^H\textbf{w}_j s_j + \epsilon_k,\nonumber \\
R_k &= \log_2 (1+\Gamma_k); \ \Gamma_k = \tfrac{|\textbf{h}_{k}^H\textbf{w}_k|^2}{\underset{i \neq k}{\sum}|\textbf{h}_{k}^H\textbf{w}_i|^2 + \sigma_k^2}.  
\end{align}
Here, $\epsilon_k \sim \mathcal{CN} \left(0, \sigma_{k}^2\right)$ is additive white Gaussian noise (AWGN) with power $\sigma_k^2$. The BS-generated transmit signal $\mathbf{s}$ is known to the sensing processor. %both the beamformers and the sensing covariance contribute to the sensing performance through the aggregated transmit covariance $\mathbf{R}_x$.

\subsection{Extended Target Model}
Unlike existing PA-assisted ISAC studies with point-target models~\cite{11197530,qin2025joint,mao2025multi,li2025pinching,guo2025learning,ConfISAC}, we model the spatial extent of the ET under a PA-induced, non-uniform multiview sensing geometry that differs from conventional single-view and cooperative radar settings~\cite{gu2026cooperative,blockage}. To capture this geometry compactly and tractably, we adopt a low-order modified truncated Fourier series (TFS) model for the horizontal footprint of the stationary 3D ground-based ET~\cite{wang20263d,garcia2022cramer}. Specifically, the local frame is centered at the ET reference point \((x_0,y_0,0)\), with its $+\bar{x}$-axis aligned with the target heading $\varphi$ relative to the global $+x$-axis. The intrinsic contour parameter $u\in [0,2\pi)$, distinct from $\varphi$, defines the local coordinates as~\cite{garcia2022cramer}
\begin{align}
\bar{x}(u)=\sum\nolimits_{q=1}^{Q} a_q\cos(qu), \
\bar{y}(u)=\sum\nolimits_{q=1}^{Q} b_q\sin(qu).
\end{align}
Here, $a_q,b_q\in\mathbb{R}$ denote the Fourier coefficients, $Q$ controls the contour resolution, and the zeroth-order terms are absorbed into the target reference point $\textbf p_0=[x_0,y_0,0]^\top$~\cite{wang2024cramer}.
With height $H>0$ above the ground, the local ET surface is parameterized by the intrinsic coordinate $v\in[0,2]$ as
\begin{align}
\bar{\textbf p}(u,v) &= [\bar{x}(u),\bar{y}(u),vH]^\top, 0\leq v\leq1, \nonumber \\
\bar{\textbf p}(u,v) &= [(2-v)\bar{x}(u),(2-v)\bar{y}(u),H]^\top, 1<v\leq2,
\end{align}
where the two cases describe the lateral surface and the top face, respectively. The global ET surface is $\mathcal C=\{\mathbf p(u,v)\,|\,u\in[0,2\pi),v\in[0,2]\}$, where $\mathbf p(u,v)=\mathbf p_0+\mathbf V(\varphi)\bar{\mathbf p}(u,v)=[x(u,v),y(u,v),z(u,v)]^\top$ and $\mathbf V(\varphi)$ is the rotation matrix by $\varphi$ about the $z$-axis. We assume that the simple footprint satisfies $\bar x(u)\bar y'(u)-\bar y(u)\bar x'(u)>0$, i.e., it is traversed counterclockwise and is star-shaped about the local origin, ensuring a nonoverlapping radial top parameterization.

\begin{figure}[t]
    \centering
    \subfigure[Geometric configuration of the 3D ET.]{
        \includegraphics[width=1.9in]{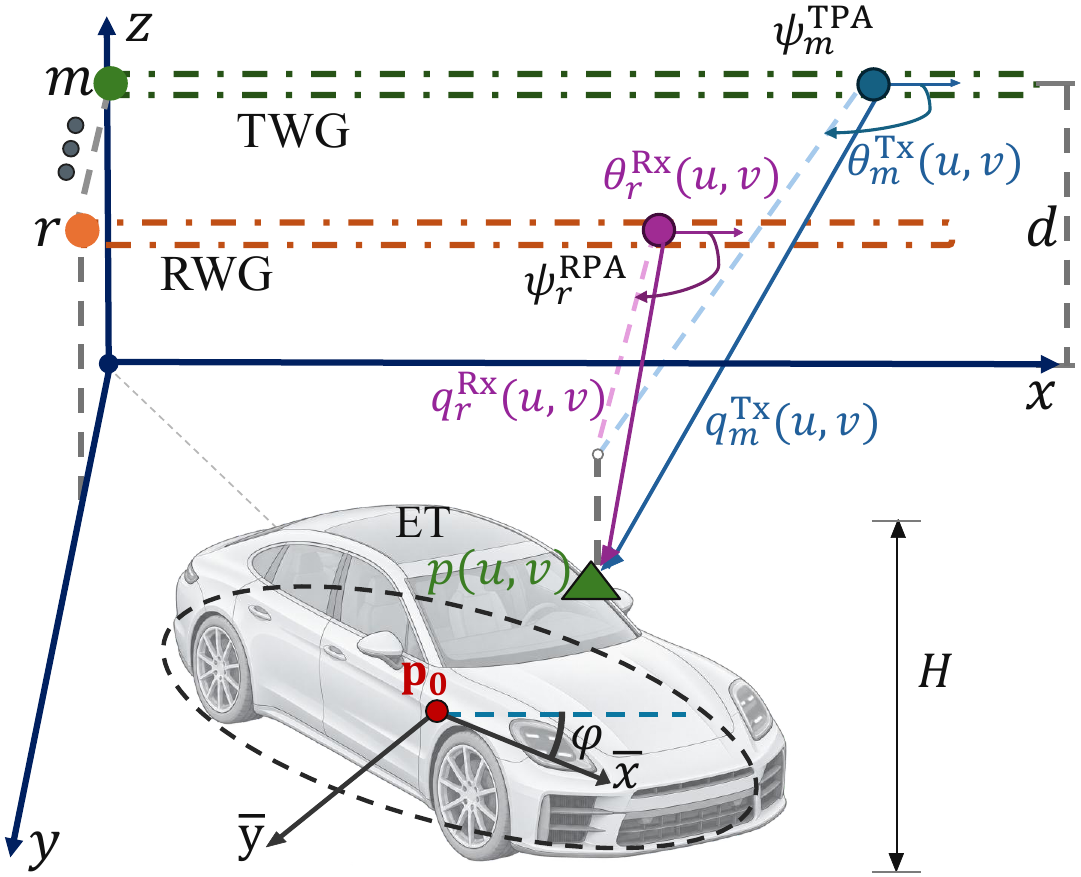}
    }\hspace{-0.6em}
    \subfigure[Power strength.]{
        \includegraphics[width=1.2in]{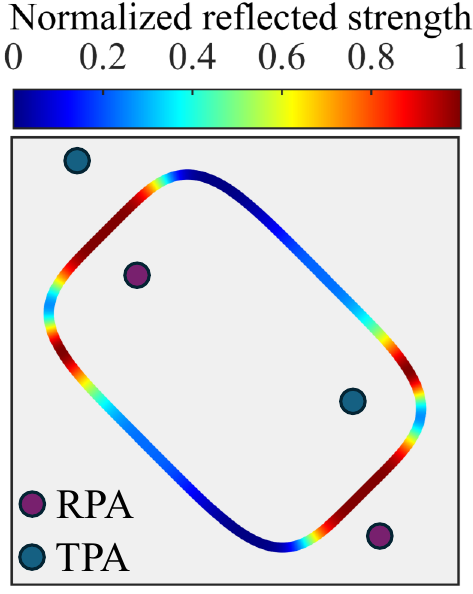}
    }
    \vspace{-0.6em}
    \caption{Illustration of the 3D ET geometry and its 2D contour  specialization.}
    \label{fig: Extended}
    \vspace{-1.2em}
\end{figure}

As illustrated in Fig.~\ref{fig: Extended}(a), the PAs observe the ET through 3D LoS links with the following relative vectors
\begin{align}
\mathbf q^{\rm Tx/Rx}_n(u,v)=\mathbf p(u,v)-\bm\psi^{\rm TPA/RPA}_n,
\label{eq:relvec}
\end{align}
whose unit vectors are  $\hat{\mathbf q}^{\rm Tx/Rx}_n(u,v)=\mathbf q^{\rm Tx/Rx}_n(u,v)/\|\mathbf q^{\rm Tx/Rx}_n(u,v)\|_2$. For nonzero horizontal projections, $\theta^{\rm Tx/Rx}_n(u,v)$ and $\theta^{\rm Tx/Rx}_{o,n}$ denote the azimuths from the corresponding PA toward the surface point and reference center, respectively, measured counterclockwise from the global $+x$-axis. The bistatic propagation distance is $L_{m,r}(u,v)=\|\mathbf q^{\rm Tx}_m(u,v)\|_2+\|\mathbf q^{\rm Rx}_r(u,v)\|_2,\forall m\in\mathcal N_{\rm t},r\in\mathcal N_{\rm r}$.

Following the subsection-based ET model in \cite{wang2024cramer,garcia2022cramer}, we partition the ET surface into $I$ disjoint subsections $\mathcal C_i$, $i=1,\ldots,I$, with fixed interior parameters $(\tilde u_i,\tilde v_i)$ and representative points $\mathbf p_i=\mathbf p(\tilde u_i,\tilde v_i)=[x_i,y_i,z_i]^\top$. The subsection weight is the geometry-dependent surface area normalized by $1\,{\rm m}^2$, i.e., $l_i=\frac{1}{1\,{\rm m}^2}\iint_{\mathcal C_i}\big\|\frac{\partial\mathbf p}{\partial u}\times\frac{\partial\mathbf p}{\partial v}\big\|_2\,{\rm d}u\,{\rm d}v$. We assume subsection boundaries remain fixed in intrinsic coordinates when differentiating the sensing response, no subsection spans the side--top edge $v=1$, and representative points lie away from the top-coordinate singularity at $v=2$ \cite{wang20263d}. Under this normalization, the random local reflectivity of subsection $i$ is modeled as $\alpha_i\sim\mathcal{CN}(0,1)$, with $\bm\alpha\triangleq[\alpha_1,\ldots,\alpha_I]^\top$.

The ET parameters of interest are $\bm\vartheta\triangleq[x_0,y_0,\varphi,H]^\top\in\mathbb R^4$, whereas the contour coefficients $\bm\kappa\triangleq[a_1,\ldots,a_Q,b_1,\ldots,b_Q]^\top\in\mathbb R^{2Q}$ are treated as partially known nuisance parameters. Using nominal estimates $(\hat{\bm\kappa},\hat H)$ from initial acquisition or previous sensing frames\footnote{We consider system operation following an initial acquisition phase, in which preliminary sensing \cite{liu2026extended} and pilot-assisted positioning provide nominal target estimates, their uncertainty statistics, and user locations \cite{du2022integrated}. The target estimates can subsequently be refined using sensing observations \cite{wahlstrom2015extended}. The acquisition overhead is beyond the scope of this paper.} \cite{liu2026extended,garcia2022cramer,gu2026cooperative}, we adopt independent local Gaussian priors $\bm\kappa\sim\mathcal N(\hat{\bm\kappa},\mathbf C_{\bm\kappa})$ and $H\sim\mathcal N(\hat H,\sigma_H^2)$, where $\mathbf C_{\bm\kappa}$ and $\sigma_H$ denote the covariance of the contour-coefficient estimation errors and the standard deviation of the height-estimation error, respectively. These priors describe estimation uncertainty rather than physical target variation, with information $\bm\Pi_{\bm\kappa}=\mathbf C_{\bm\kappa}^{-1}$ for nonsingular $\mathbf C_{\bm\kappa}$ and $\Pi_H=\sigma_H^{-2}$, where $\mathbf C_{\bm\kappa}\to\mathbf 0$ and $\bm\Pi_{\bm\kappa}=\mathbf 0$ represent the known and uninformative contour limits, respectively. Moreover, a small $Q$ suffices for a coarse contour description, while multiple PA viewpoints offer additional geometric diversity \cite{garcia2022cramer,wahlstrom2015extended}.

\subsection{Sensing Model}

Following the angle-dependent ET scattering model in~\cite{garcia2022cramer} and the look-angle-dependent RCS diversity~\cite{du2022integrated}, the echo from each subsection depends on its 3D Tx/Rx viewing directions. Let $\mathbf n^{\rm out}_i\triangleq\tfrac{(\partial\mathbf p/\partial u)\times(\partial\mathbf p/\partial v)}{\|(\partial\mathbf p/\partial u)\times(\partial\mathbf p/\partial v)\|_2}\big|_{(\tilde u_i,\tilde v_i)}$ denote the outward unit normal at $\mathbf p_i$. For nonzero PA--subsection separations, the Tx- and Rx-side incidence factors are $\cos\psi^{\rm Tx}_{n,i}=\max\big(-(\mathbf n^{\rm out}_i)^\top\hat{\mathbf q}^{\rm Tx}_n(\tilde u_i,\tilde v_i),0\big)$ and $\cos\psi^{\rm Rx}_{n,i}=\max\big(-(\mathbf n^{\rm out}_i)^\top\hat{\mathbf q}^{\rm Rx}_n(\tilde u_i,\tilde v_i),0\big)$, respectively. Accordingly, the deterministic PA-pair angular scattering weight, which yields the contour-dependent reflected strength\footnote{The 2D specialization restricts scattering to the footprint boundary at a known elevation, with outward in-plane normals. Since the height is known, its parameter and prior are omitted, leaving $\bm\vartheta_{\rm 2D}=[x_0,y_0,\varphi]^\top$.} in Fig.~2(b), is $\omega_{m,r,i}=\big(\cos\psi^{\rm Tx}_{m,i}\cos\psi^{\rm Rx}_{r,i}\big)^{\frac{\mu_s+1}{2}},\forall m\in\mathcal N_{\rm t},r\in\mathcal N_{\rm r}$, where the known surface-roughness parameter $\mu_s\geq0$ guarantees $0\leq\omega_{m,r,i}\leq1$. Coincident views give power proportional to $(\cos\psi)^{2(\mu_s+1)}$. Hence, the effective response from the $m$-th waveguide to the $r$-th waveguide via subsection $i$ is
\begin{equation}
\bar g_{m,r,i} = \tfrac{\eta \omega_{m,r,i}\tilde{h}_{m}^{\rm Tx}\tilde{g}_{r}^{\rm Rx} \exp\big(-j\tfrac{2\pi}{\lambda}L_{m,r}(\tilde{u}_i,\tilde v_i)\big)} {\|\textbf q_{m}^{\rm Tx}(\tilde{u}_i,\tilde v_i)\|_2 \|\textbf q_{r}^{\rm Rx}(\tilde{u}_i,\tilde v_i)\|_2},
\end{equation}
where the actual random response is $g_{m,r,i} = \sqrt{l_i}\alpha_i\bar g_{m,r,i}$ and the in-waveguide phase shift is $\tilde{g}_{r}^{\rm Rx} = e^{-j\frac{2\pi}{\lambda_g}\hspace{-0.5mm}\left\|\hspace{-0.4mm}\bm{\psi}_r^{\rm{FP}} \hspace{-0.8mm}-\hspace{-0.2mm} \bm{\psi}_{r}^{\rm RPA}\hspace{-0.6mm}\right\|}$.
%\textcolor{blue}{If either link is obstructed, set $\bar g_{m,r,i}=0$. The local derivatives are evaluated within regular regions with unchanged visibility and no grazing incidence.}

Hence, by letting $[\mathbf G_i]_{r,m}=\bar g_{m,r,i}$, $\forall m,r\in\mathcal N$, the received sensing signal\footnote{Direct TPA--RPA leakage is assumed to be perfectly canceled, while target-induced downlink signals and user reflections are neglected since their received power is assumed to be negligible relative to the dominant signal~\cite{guo2025learning}.} stacked over all waveguides is given by %\cite{guo2025learning}.
\begin{equation}\label{eq: rec}
\mathbf y_s=\mathbf T_{\rm Rx}^{\rm D}\Big(\sum_{i=1}^{I}\sqrt{l_i}\alpha_i\mathbf G_i\mathbf T_{\rm Tx}^{\rm D}\mathbf s+\mathbf z_s\Big),
\end{equation}
where $\mathbf z_s\sim\mathcal{CN}(\mathbf 0,\sigma_s^2\mathbf I_N)$ is the residual disturbance with $\sigma_{s}^2 \textbf{I}_{N}$ as the noise covariance matrix.

\subsection{CSI Acquisition and Uncertainty Modeling}
Channel state information (CSI) acquisition in PASS is challenging because PA repositioning alters the propagation channels and complicates channel tracking~\cite{xiao2025channel}. Given the high-resolution angle and distance estimation capabilities of near-field LoS localization and ISAC systems~\cite{lu2022near,gao2025integrated}, we assume user-location estimates are available and neglect their estimation errors~\cite{hu2021robust}, while explicitly retaining mechanical PA-position errors.

\textit{Sensing Side:} TPA and RPA position errors perturb the bistatic propagation lengths, 3D viewing directions, and PA-pair angular scattering weights. We thus retain the joint perturbation set $\mathcal{U}$ defined after (1) for the worst-case HBCRB evaluation.

\textit{Communication Side:} Only TPA errors affect the communication channels. According to (1), $ \textbf{h}_k(\mathcal{U}_{\mathrm{T}}) = \hat{\textbf{h}}_k + \Delta\textbf{h}_k(\mathcal{U}_{\mathrm{T}})\in \mathbb{C}^{N \times 1}, \forall k$, where $\hat{\textbf{h}}_k$ is determined by the known user locations and nominal
TPA positions, $\mathcal{U}_{\mathrm{T}} \triangleq [\Delta x_1^{\mathrm{TPA}}, \ldots, \Delta x_N^{\mathrm{TPA}}]^\top$, $|\Delta x_n^{\mathrm{TPA}}| \leq \xi_n^{\rm Tx}$, and $\Delta\textbf{h}_k(\mathcal{U}_{\mathrm{T}})$ captures the resulting CSI mismatch. To facilitate tractable robust optimization, the geometry-induced uncertainty set is outer-bounded by $\tilde{\mathcal{U}}_k \triangleq \left\{\Delta\textbf{h}_k \in \mathbb{C}^{N\times 1}\;\middle|\; \|\Delta\textbf{h}_k\|_2 \leq \widetilde{\xi}_k\right\}, \forall k \in \mathcal{K}$,
where the closed-form radius $\widetilde{\xi}_k$ is given in Proposition 1.

\textbf{Proposition 1.} \textit{Under the PA-positioning uncertainty model in (1), the CSI error of user $k$ satisfies}
\begin{align}\label{eq: BateError}
\|\Delta\textbf{h}_k\|_2 \leq \widetilde{\xi}_k \hspace{-0.7mm}\triangleq \hspace{-0.7mm}\Big(\sum_{n=1}^{N}\eta\!\left[\left(\tfrac{\Delta R_{n,k}^{\star}}{\hat{r}_{n,k}r_{n,k}^{\mathrm{LB}}}\right)^2+\tfrac{2\,\Omega(\bar{g}_{n,k}^{\mathrm{cpl}})}{\hat{r}_{n,k}r_{n,k}^{\mathrm{LB}}}\right]\Big)^{1/2},
\end{align}
\textit{where $\Omega(x)\triangleq 1-\cos(x)$ for $x<\pi$ and $\Omega(x)\triangleq 2$ otherwise. For waveguide $n$, let $r_{n,k}(x)\triangleq \sqrt{(x_k-x)^2+(y_k-D_n)^2+d^2}$ and $\hat{r}_{n,k}\triangleq r_{n,k}(\hat{x}_n^{\mathrm{TPA}})$. Since the nominal position satisfies $\xi_n^{\rm Tx}\leq \hat{x}_n^{\mathrm{TPA}}\leq L-\xi_n^{\rm Tx}$, the admissible perturbation interval is simply $\delta\in[-\xi_n^{\rm Tx},\xi_n^{\rm Tx}]$. Define the maximum endpoint distance deviation as $\Delta R_{n,k}^{\star}\triangleq \max\{|r_{n,k}(\hat{x}_n^{\mathrm{TPA}}-\xi_n^{\rm Tx})-\hat{r}_{n,k}|,\;|r_{n,k}(\hat{x}_n^{\mathrm{TPA}}+\xi_n^{\rm Tx})-\hat{r}_{n,k}|\}$, the distance lower bound as $r_{n,k}^{\mathrm{LB}}\triangleq \sqrt{\left([|x_k-\hat{x}_n^{\mathrm{TPA}}|-\xi_n^{\rm Tx}]^+\right)^2+(y_k-D_n)^2+d^2}$, and the coupled phase excursion as $g_{n,k}(\delta)\triangleq \frac{2\pi}{\lambda}\bigl(r_{n,k}(\hat{x}_n^{\mathrm{TPA}}+\delta)-\hat{r}_{n,k}\bigr)+\frac{2\pi}{\lambda_g}\delta$, with $\bar{g}_{n,k}^{\mathrm{cpl}}\triangleq \max\{|g_{n,k}(-\xi_n^{\rm Tx})|,\;|g_{n,k}(\xi_n^{\rm Tx})|\}$.}

\textit{Proof.} For $|\delta|\le\xi_n^{\rm Tx}$, let $r_\delta=r_{n,k}(\hat x_n^{\rm TPA}+\delta)$ and $\Delta h_{n,k}(\delta)=h_{n,k}(\hat x_n^{\rm TPA}+\delta)-\hat h_{n,k}$, where $\hat h_{n,k}=[\hat{\mathbf h}_k]_n$. Since the two channel coefficients have magnitudes $\tfrac{\sqrt\eta}{r_\delta}$ and $\tfrac{\sqrt\eta}{\hat r_{n,k}}$ and phase difference $g_{n,k}(\delta)$, the law of cosines yields
\begin{align}
|\Delta h_{n,k}(\delta)|^2=\eta\Big[\big(\tfrac{1}{r_\delta}-\tfrac{1}{\hat r_{n,k}}\big)^2+\tfrac{2 (1-\cos g_{n,k}(\delta))}{r_\delta\hat r_{n,k}}\Big].\label{eq: CSI_identity}
\end{align}
Since $d>0$ implies $|\hat x_n^{\rm TPA}+\delta-x_k|<r_\delta$ and $\lambda_g=\lambda/\eta_{\rm eff}$ with $\eta_{\rm eff}>1$, $g'_{n,k}(\delta)>2\pi(\eta_{\rm eff}-1)/\lambda>0$. Hence, $g_{n,k}(\delta)\in[g_{n,k}(-\xi_n^{\rm Tx}),g_{n,k}(\xi_n^{\rm Tx})]$, i.e., $|g_{n,k}(\delta)|\le\bar g^{\rm cpl}_{n,k}$. As $1-\cos(\cdot)$ is even, increases on $[0,\pi]$, and is bounded by $2$, $1-\cos g_{n,k}(\delta)\le\Omega(\bar g^{\rm cpl}_{n,k})$. The convexity of $r_{n,k}(\cdot)$ yields $|r_\delta-\hat r_{n,k}|\le\Delta R^\star_{n,k}$, and $r_\delta\ge r^{\rm LB}_{n,k}$ since $r^{\rm LB}_{n,k}$ is the minimum distance over the interval. Substituting into~\eqref{eq: CSI_identity} bounds $|\Delta h_{n,k}(\delta)|^2$ by the $n$-th summand of~\eqref{eq: BateError}, and summing over $n$ proves~\eqref{eq: BateError}, as $[\Delta\mathbf h_k]_n$ depends only on $\Delta x_n^{\rm TPA}$. \hfill$\square$
\\ \textit{\textbf{Remark 1}}: 
In the small-phase perturbation regime enabled by modern linear actuators~\cite{LU2026}, the phase- and distance-error terms in~\eqref{eq: BateError} scale as $\mathcal{O}((\xi_n^{\rm Tx})^2\hat{r}_{n,k}^{-2}(\lambda^{-1}+\lambda_g^{-1})^2)$ and $\mathcal{O}((\xi_n^{\rm Tx})^2\hat{r}_{n,k}^{-4})$, respectively. Hence, at $f_c=28$~GHz, the phase-error term can exceed the distance-error term by five or more orders of magnitude~\cite {ding2024flexible}, depending on the geometry.

\section{Problem Statement}
\subsection{Hybrid BCRB-Based Metric for the Extended Target}
We derive the HBCRB for ET sensing under PASS-ISAC. Based on~\eqref{eq: rec}, with $\textbf{T}_{\rm Tx}^{\rm D}\textbf{s}=\textbf{s}$ for binary waveguide modes, the ET response dictionary is $\textbf{A}_{\rm ET} \triangleq [\sqrt{l_1}\textbf{T}_{\rm Rx}^{\rm D}\textbf{G}_1\textbf{s}, \ldots, \sqrt{l_I}\textbf{T}_{\rm Rx}^{\rm D}\textbf{G}_I\textbf{s}] \in \mathbb{C}^{N \times I}$, such that $\textbf{y}_s = \textbf{A}_{\rm ET}\bm{\alpha}+\textbf{n}_c$, where $\mathbf{n}_{\mathrm{c}}\triangleq\mathbf{T}^{\mathrm{D}}_{\mathrm{Rx}}\mathbf{z}_s
\sim\mathcal{CN}(\mathbf{0},\boldsymbol{\Sigma}_{\mathrm{c}})$ is the noise passed through
the receive selection, with $\boldsymbol{\Sigma}_{\mathrm{c}}=\sigma_s^2\mathbf{T}^{\mathrm{D}}_{\mathrm{Rx}}$.
For binary $\bm{\tau}$, let $\textbf{S}_{\rm R}\in\{0,1\}^{|N_r|\times N}$ satisfy $\textbf{S}_{\rm R}^\top\textbf{S}_{\rm R}=\textbf{T}_{\rm Rx}^{\rm D}$ and $\textbf{S}_{\rm R}\textbf{S}_{\rm R}^\top=\textbf{I}_{N_r}$.
Conditional on $(\bm{\alpha},\bm{\gamma},\textbf{s})$, $\bar{\textbf{y}}_s=\textbf{S}_{\rm R}\textbf{y}_s\sim\mathcal{CN}(\textbf{S}_{\rm R}\textbf{A}_{\rm ET}\bm{\alpha},\bar{\bm{\Sigma}}_{\rm c})$, where $\bar{\bm{\Sigma}}_{\rm c}=\sigma_s^2\textbf{I}_{N_r}$ and $\bm{\Sigma}_{\rm c}^{\dagger}=\sigma_s^{-2}\textbf{T}_{\rm Rx}^{\rm D}$~\cite{wang2024cramer}.
Define $\bm{\gamma}=[\bm{\vartheta}^\top,\bm{\kappa}^\top]^\top\in\mathbb{R}^{4+2Q}$, $\bar{\bm{\alpha}}=[\Re\{\bm{\alpha}\}^\top,\Im\{\bm{\alpha}\}^\top]^\top$, $\bm{\vartheta}_{\rm tot}=[\bm{\gamma}^\top,\bar{\bm{\alpha}}^\top]^\top$, and $\mathcal{P}=\{1,\ldots,4+2Q\}$.
Up to parameter-independent terms, the log-likelihood and total log-density, including the contour and height priors, are
\begin{align}
\ell_{\rm s}
&\doteq -(\textbf{y}_s-\textbf{A}_{\rm ET}\bm{\alpha})^H
\bm{\Sigma}_{\rm c}^{\dagger}
(\textbf{y}_s-\textbf{A}_{\rm ET}\bm{\alpha}), \nonumber \\
\ell_{\rm tot}
&\doteq \ell_{\rm s}
-\tfrac{(\bm{\kappa}-\hat{\bm{\kappa}})^\top
\bm{\Pi}_{\bm{\kappa}}(\bm{\kappa}-\hat{\bm{\kappa}}) + \Pi_H(H-\hat H)^2}{2} 
-\bm{\alpha}^H\bm{\alpha}.
\end{align}
All likelihood information below is evaluated at the nominal estimates $(\bm{\kappa},H)=(\hat{\bm{\kappa}},\hat H)$, locally approximating the average over the independent footprint and height priors~\cite{liu2021cramer,liu2026extended}.
Define $\bm{\Pi}_{\bm{\vartheta}}=\operatorname{diag}(0,0,0,\Pi_H)$ and $\bm{\Pi}_{\bm{\gamma}}=\operatorname{blkdiag}(\bm{\Pi}_{\bm{\vartheta}},\bm{\Pi}_{\bm{\kappa}})$.
Since $\bm{\alpha}$ is zero-mean and independent of the geometry, the local hybrid FIM, averaged over $\textbf{s}$, is
\begin{align}\label{eq: HFIM}
\textbf{J}_{\rm H}
&= -\mathbb{E}_{\textbf{s},\textbf{y}_s,\bm{\alpha}} \left[\nabla_{\bm{\vartheta}_{\rm tot}}^2\ell_{\rm tot}\right] = \textbf{J}^{\rm L}+\textbf{J}^{\rm P} \nonumber \\
&= \operatorname{blkdiag}\!\left( \textbf{J}_{\bm{\gamma}\bm{\gamma}}^{\rm L} +\bm{\Pi}_{\bm{\gamma}}, \textbf{J}_{\bar{\bm{\alpha}},\bar{\bm{\alpha}}}^{\rm L} +2\textbf{I}_{2I} \right),
\end{align}
where $\textbf{J}^{\rm L}$ and $\textbf{J}^{\rm P}$ denote the likelihood and prior information matrices, respectively.

%For $p\in\mathcal{P}$, define $\nabla_{\textbf{G}_i,\gamma_p}\triangleq\partial\textbf{G}_i/\partial\gamma_p$ and $\textbf{B}_{i,p}\triangleq\tfrac{\partial(\sqrt{l_i}\textbf{G}_i)}{\partial\gamma_p}$. The subsection area $l_i$ is invariant to $x_0,y_0,\varphi$; this product derivative retains both area and response derivatives for height and footprint coefficients. With $\mathbb{E}\{\textbf{s}\textbf{s}^H\}=\textbf{R}_x$, the likelihood FIM entry for $p,q\in\mathcal{P}$ is

For $p\in\mathcal{P}$, define $\nabla_{\textbf{G}_i,\gamma_p}\triangleq\partial\textbf{G}_i/\partial\gamma_p$ and
$\textbf{B}_{i,p}\triangleq\tfrac{\partial(\sqrt{l_i}\textbf{G}_i)}{\partial\gamma_p}$.
Since the subsection area $l_i$ is invariant to $x_0,y_0,\varphi$, $\textbf{B}_{i,p}$ contains area derivatives only for $H$ and $\bm{\kappa}$. With $\mathbb{E}\{\textbf{s}\textbf{s}^H\}=\textbf{R}_x$, the likelihood FIM entry for $p,q\in\mathcal{P}$ is
\begin{align}\label{eq: contour_pp}
[\textbf{J}^{\rm L}_{\bm{\gamma}\bm{\gamma}}]_{p,q}=2\Re\Big\{\sum_{i=1}^{I}\text{Tr}\left(\textbf{B}_{i,p}^H\textbf{T}_{\rm Rx}^{\rm D}\bm{\Sigma}_{\rm c}^{\dagger}\textbf{T}_{\rm Rx}^{\rm D}\textbf{B}_{i,q}\textbf{R}_x\right)\Big\}.
\end{align}
With $\mathbf{M}_{\bm{\kappa}}=\mathbf{J}^{\rm L}_{\bm{\kappa},\bm{\kappa}}+\bm{\Pi}_{\bm{\kappa}}$ evaluated at $\hat{\bm{\kappa}}$~\cite{garcia2022cramer}, the Schur complement eliminates only $\bm{\kappa}$, retaining $H$ in the four-dimensional target-parameter equivalent FIM (EFIM)\footnote{Following the standard CRB/HCRB regularity conditions, we assume $\mathbf{M}_{\bm{\kappa}}\succ\mathbf{0}$ and $\mathbf{J}^{\rm F}_{\bm{\vartheta}}\succ\mathbf{0}$ for the four parameters of interest~\cite{liu2021cramer,garcia2022cramer,gu2026cooperative}.}~\cite{wang2024cramer}:
\begin{equation}\label{eq:pose_EFIM}
\mathbf{J}^{\rm F}_{\bm{\vartheta}}=\mathbf{J}^{\rm L}_{\bm{\vartheta},\bm{\vartheta}}+\bm{\Pi}_{\bm{\vartheta}}-\mathbf{J}^{\rm L}_{\bm{\vartheta},\bm{\kappa}}\mathbf{M}_{\bm{\kappa}}^{-1}\mathbf{J}^{\rm L}_{\bm{\kappa},\bm{\vartheta}}.
\end{equation}
%Under the adopted local approximation, we define the local HBCRB design metric as $\mathbf{C}_{\bm{\vartheta}}=(\mathbf{J}^{\rm F}_{\bm{\vartheta}})^{-1}$. The horizontal position, height, and yaw orientation error bounds are ${\rm PEB}=\sqrt{[\mathbf{C}_{\bm{\vartheta}}]_{1,1}+[\mathbf{C}_{\bm{\vartheta}}]_{2,2}}$, ${\rm HEB}=\sqrt{[\mathbf{C}_{\bm{\vartheta}}]_{4,4}}$, and ${\rm OEB}=\sqrt{[\mathbf{C}_{\bm{\vartheta}}]_{3,3}}$, respectively. To balance their their different units and relative importance, we define the weighted sensing objective with $\bm{\aleph}_{\bm{\vartheta}}=\text{diag}(\aleph_x,\aleph_y,\aleph_o,\aleph_h)\succeq\mathbf{0}$, as

Under the adopted local approximation, we define the local HBCRB design metric as $\mathbf{C}_{\bm{\vartheta}}=(\mathbf{J}^{\rm F}_{\bm{\vartheta}})^{-1}$. The horizontal position, height, and yaw orientation error bounds are $\mathrm{PEB}=\sqrt{[\mathbf{C}_{\bm{\vartheta}}]_{1,1}+[\mathbf{C}_{\bm{\vartheta}}]_{2,2}}$, $\mathrm{HEB}=\sqrt{[\mathbf{C}_{\bm{\vartheta}}]_{4,4}}$, and $\mathrm{OEB}=\sqrt{[\mathbf{C}_{\bm{\vartheta}}]_{3,3}}$, respectively. To balance their different units and relative importance, we define the weighted sensing objective with $\bm{\aleph}_{\bm{\vartheta}}=\operatorname{diag}(\aleph_x,\aleph_y,\aleph_o,\aleph_h)\succ\mathbf{0}$ and $\aleph_x=\aleph_y=\aleph_h$ as
\begin{align}\label{eq:HBCRB}
C_{\bm{\vartheta}}^{\rm E}=\text{Tr}(\bm{\aleph}_{\bm{\vartheta}}\textbf{C}_{\bm{\vartheta}}).
\end{align}
\vspace{-1.5em}
\\ \textit{\textbf{Remark 2}}:
The EFIM in~\eqref{eq:pose_EFIM} couples the transmit covariance, PA geometry, and mode-dependent noise weighting, while footprint uncertainty introduces information loss via the Schur complement. These motivate jointly optimizing waveguide modes, beamforming, sensing covariance, and PA positions.
\\ \textit{\textbf{Remark 3}}:
Shorter Tx--target--Rx propagation distances provide stronger two-hop path gains, but clustered PA pairs may exhibit similar bistatic sensitivity directions, leaving them poorly resolved. In contrast, complementary Tx/Rx viewing angles can improve EFIM conditioning and orientation observability. The subsequent robust design balances proximity and viewing diversity under QoS and PA-position uncertainty.
\\ \textit{\textbf{Remark 4}}:
%A point target (PT), commonly adopted in~\cite{11197530,qin2025joint,mao2025multi,li2025pinching,guo2025learning,ConfISAC}, can be viewed as an unresolved-extent reduction of the proposed ET model under a common-response approximation $\textbf{G}_i\approx\textbf{G}_{\rm PT}(x_0,y_0)\in\mathbb{C}^{N\times N}$ at a fixed reference elevation. For a fixed surface, including its height $H$, the aggregate RCS is $\alpha_{\rm PT}=\sum_{i=1}^{I}\sqrt{l_i}\alpha_i$, with $\sigma_{\rm PT}^2=\mathbb{E}\{|\alpha_{\rm PT}|^2\}=\sum_{i=1}^{I}l_i$. Substitution into~\eqref{eq: contour_pp} gives the PT localization FIM for $[x_0, y_0]^\top$, while no orientation or physical height counterparts. The PT baseline therefore uses the position-only weighted HBCRB.
Existing works commonly adopt the point-target (PT) model, e.g.,~\cite{11197530,qin2025joint,mao2025multi,li2025pinching,guo2025learning,ConfISAC}, which can be viewed as an unresolved-extent reduction of our ET model under the common-response approximation $\textbf{G}_i\approx\textbf{G}_{\rm PT}(x_0,y_0)\in\mathbb{C}^{N\times N}$ at a fixed elevation. For fixed contour coefficients and height $H$, the aggregate RCS is $\alpha_{\rm PT}=\sum_{i=1}^{I}\sqrt{l_i}\alpha_i$, with $\sigma_{\rm PT}^2=\mathbb{E}\{|\alpha_{\rm PT}|^2\}=\sum_{i=1}^{I}l_i$. Substituting this approximation into~\eqref{eq: contour_pp} gives the PT FIM for $[x_0, y_0]^\top$, without corresponding orientation or height counterparts. The PT baseline therefore uses the position-only HBCRB.

%The PT reference uses the position-only weighted HBCRB (C_{\mathrm{PT}}=\operatorname{Tr}[\aleph_{\mathbf p}(\mathbf J_{\mathbf p}^{\mathrm{PT}})^{-1}]), where (\mathbf p=[x_0,y_0]^T) and (\aleph_{\mathbf p}=\operatorname{diag}(\aleph_x,\aleph_y)).

\vspace{-0.4em}
\subsection{Problem Formulation}
\vspace{-0.2em}
We jointly optimize the communication beamforming, sensing covariance, nominal PA positions, and binary waveguide modes to minimize the worst-case ET-parameter HBCRB under PA-position uncertainty:
\begin{align}
&\underset{\textbf{w}_k, \ \hat{x}^{\rm{TPA}}_{n},\ \hat{x}^{\rm{RPA}}_n, \ \bm{\tau}, \ \textbf{R}_s \bm{\succeq 0}} {\rm{minimize}} \hspace{3mm} \underset{\bm{\Psi} \in \mathcal{U} }{\max}\ C_{\bm{\vartheta}}^{\rm E}  \nonumber \\
\rm{s.t.}\ 
&({\rm C1})\hspace{-1.15mm}: 0 \le x_n^{\mathrm{TPA}} \le L,\ \forall \bm{\Psi}\in\mathcal U, n, \nonumber \\
&({\rm C2})\hspace{-1.15mm}: 0 \le x_n^{\mathrm{RPA}} \le L,\ \forall \bm{\Psi}\in\mathcal U, n, \nonumber \\
&({\rm C3})\hspace{-1.15mm}:\hspace{-0.7mm} \sum\nolimits_{k \in \mathcal{K}}\hspace{-0.5mm}\|\textbf{w}_k\|_2^2 + \text{Tr}(\textbf{R}_s)\hspace{-0.5mm}\leq\hspace{-0.5mm} P^{\max}\hspace{-0.5mm}, \nonumber \\
& ({\rm C4})\hspace{-1.15mm}:\hspace{-1mm} \sum\nolimits_{k \in \mathcal{K}}\hspace{-0.6mm}|w_{k,n}|^2 \hspace{-0.75mm} + [\textbf{R}_s]_{n,n} \leq\hspace{-0.65mm} \tau_n P^{\max}_n\hspace{-0.5mm}, \forall n, \nonumber \\
& ({\rm C5})\hspace{-1.15mm}:\hspace{-0.5mm} K \leq \textbf{1}^{\top}\bm{\tau} \leq N-1, \ ({\rm C6})\hspace{-1.15mm}:\hspace{-2mm} \underset{\Delta\textbf{h}_k \in \tilde{\mathcal{U}}_k}{\min} \hspace{-1.15mm} R_k \geq R^{\rm Req}_{{\rm min}, k}, \, \forall k. \nonumber \\
%&({\rm C6}): \sum_{k \in \mathcal{K}} R_k \geq R^{\rm Req}_{\rm min}.
&({\rm C7})\hspace{-1.15mm}:\hspace{-0.5mm} \tau_n \in \{0, 1\}, \forall n,
\label{eq: formulation}
\end{align}
Constraints $({\rm C1})$ and $({\rm C2})$ ensure that the actual PA positions remain within the waveguides under all admissible perturbations. Constraints $({\rm C3})$ and $({\rm C4})$ impose the total BS power limit $P^{\max}$ and the per-waveguide power budgets $P_n^{\max}, \forall n$, respectively. Constraint $({\rm C4})$ also couples communication and sensing transmission to the binary modes, with $\tau_n=0$ restricting waveguide $n$ to reception mode. Constraints $({\rm C5})$ and $({\rm C7})$ enforce simultaneous transmission/reception availability and binary mode assignments, respectively, while $({\rm C6})$ guarantees the QoS requirements $R^{\rm Req}_{\min,k}, \forall k$, under worst-case bounded PA-position errors.

\section{Problem Transformation}
The optimization problem in~\eqref{eq: formulation} is highly nonconvex and challenging to solve globally due to the coupled design variables, semi-infinite PA-position uncertainty, and nonconvex HBCRB and fractional QoS terms. To facilitate the development of a computationally efficient solution, we firstly introduce the lifted beamforming matrices as $\textbf{W}_k = \textbf{w}_k \textbf{w}_k^H, \forall k$, define the required SINR threshold as $\Gamma^{\rm Req}_{{\rm min},k} = 2^{R^{\rm Req}_{{\rm min},k}}-1$, introduce an auxiliary matrix $\textbf{A} \in \mathbb{S}_+^{4}$ and equivalently upper-bound the weighted inverse-EFIM via the Schur-complement-based linear matrix inequality (LMI) $\left[\begin{smallmatrix}
\textbf A & \bm{\aleph}_{\bm{\vartheta}}^{1/2} \\
\bm{\aleph}_{\bm{\vartheta}}^{1/2} & \textbf J_{\bm{\vartheta}}^{\rm F}
\end{smallmatrix}\right]
\succeq \textbf 0$.
To handle the PA mechanical uncertainty in the HBCRB, we introduce the following lemma.
\vspace{-0.5em}
\begin{lemma}\label{lem:robust_hbcrb_taylor}
Consider the EFIM $\mathbf{J}_{\bm{\vartheta}}^{\rm F}(\bm{\chi},\bm{\Psi})$ in \eqref{eq:pose_EFIM} for $\bm{\vartheta}=[x_0,y_0,\varphi,H]^\top$ and the weighted HBCRB metric $C_{\bm{\vartheta}}^{\rm E}(\bm{\chi},\bm{\Psi})={\rm Tr}[\bm{\aleph}_{\bm{\vartheta}}(\mathbf{J}_{\bm{\vartheta}}^{\rm F}(\bm{\chi},\bm{\Psi}))^{-1}]$ in \eqref{eq:HBCRB}, where $\bm{\chi}\triangleq\{\mathbf{W}_k,\mathbf{R}_s,\hat{x}_n^{\rm TPA},\hat{x}_n^{\rm RPA},\bm{\tau}\}$ collects the design variables. For relaxed-mode updates, $\mathbf{J}_{\bm{\vartheta}}^{\rm F}$ is evaluated through the smooth full-space sensing-noise inverse $\mathbf{M}_c(\bm{\chi},\bm{\Psi})=\mathbf{T}_{\rm Rx}^{\rm D}\bm{\Omega}_c^{-1}(\bm{\chi},\bm{\Psi})\mathbf{T}_{\rm Rx}^{\rm D}$ with $\sigma_{\rm vir}^2>0$ as a fixed known parameter used to define a smooth full-space inverse, i.e.,
\begin{align}\label{eq:omega_c_taylor}
\bm{\Omega}_c = \mathbf{T}_{\rm Rx}^{\rm D}\mathbf{C}_c\mathbf{T}_{\rm Rx}^{\rm D} + \sigma_{\rm vir}^2\mathbf{T}_{\rm Tx}^{\rm D},
\end{align}
where $\mathbf{C}_c=\sigma_s^2\mathbf{I}_N$. At binary $\bm{\tau}$, $\mathbf{M}_c=\bm{\Sigma}_c^\dagger$, and in general $\bm{\Omega}_c\succeq c_\Omega\mathbf{I}$ with $c_\Omega=\min_{0\le\zeta\le 1}[\sigma_s^2(1-\zeta)^2+\sigma_{\rm vir}^2\zeta]>0$.
On the sensing domain, assume $\mathbf M_{\bm{\kappa}}\succ\mathbf0$ and $\mathbf{J}_{\bm{\vartheta}}^{\rm F}(\bm{\chi},\bm{\Psi})\succ\mathbf0$, $\forall \bm{\Psi}\in\mathcal U$, with $\mathbf{J}_{\bm{\vartheta}}^{\rm F}$ twice continuously differentiable in $\bm{\Psi}$ on a regular neighborhood of $\mathcal U$, positive PA--surface distances, unchanged visibility, and no grazing incidence. Define $\mathbf{F}_\ell(\bm{\chi})\triangleq\left.\partial\mathbf{J}_{\bm{\vartheta}}^{\rm F}/\partial\Psi_\ell\right|_{\bm{\Psi}=\mathbf0}$ and assume $\|\partial^2\mathbf{J}_{\bm{\vartheta}}^{\rm F}/\partial\Psi_\ell\partial\Psi_s\|_2\le\bar h_{\ell,s}$ over $\mathcal U$. Define the curvature margin $c_{\rm CM}\triangleq\tfrac12\sum_{\ell,s=1}^{2N}\bar\xi_\ell\bar\xi_s\bar h_{\ell,s}$ with $\bar\xi_\ell\in\{\xi_n^{\rm Tx},\xi_n^{\rm Rx}\}$. For auxiliary matrices $\mathbf Y_\ell\in\mathbb S^4$ satisfying $\mathbf Y_\ell\succeq\mathbf0$ and $\mathbf Y_\ell\succeq\pm\mathbf F_\ell(\bm{\chi})$, let
\begin{align}\label{eq:Jlb_taylor}
\mathbf{J}_{\rm lb}(\bm{\chi}) \triangleq \mathbf{J}_{\bm{\vartheta}}^{\rm F}(\bm{\chi},\mathbf{0}) -\sum\nolimits_{\ell=1}^{2N}\bar\xi_\ell\mathbf{Y}_\ell -c_{\rm CM}\mathbf{I}_{4}.
\end{align}
Then, the semi-infinite robust HBCRB constraint $\max_{\bm{\Psi}\in\mathcal{U}}C_{\bm{\vartheta}}^{\rm E}(\bm{\chi},\bm{\Psi})\le t$ is implied by
\begin{align}\label{eq:robust_lmi_taylor}
\left[\begin{smallmatrix}
\mathbf{A} & \bm{\aleph}_{\bm{\vartheta}}^{1/2}\\
\bm{\aleph}_{\bm{\vartheta}}^{1/2} & \mathbf{J}_{\rm lb}(\bm{\chi})
\end{smallmatrix}\right]
\succeq\mathbf{0}, \
\mathbf{Y}_\ell\succeq\pm\mathbf{F}_\ell(\bm{\chi}),\,\forall\ell, \ {\rm Tr}(\mathbf{A})\le t.
\end{align}
\end{lemma}
\vspace{-0.6em}
\begin{proof}
Please refer to Appendix A.
\end{proof}
\vspace{-0.5em}
\textbf{\textit{Remark 5}}:
Motivated by the small-error regime and the availability of a strong prior on the footprint coefficients, we omit the curvature margin by setting $c_{\rm CM}=0$ in~\eqref{eq:Jlb_taylor} and adopt $\mathbf F_\ell=\left.\partial\mathbf J_{\bm{\vartheta},\bm{\vartheta}}^{\rm L}/\partial\Psi_\ell\right|_{\bm\Psi=\mathbf0}$ in the following formulation. This captures only the direct information sensitivity of $\bm{\vartheta}$ and omits the sensitivity of the footprint-elimination term and the second-order remainder. The accuracy of this approximation is empirically evaluated in Fig.~\ref{fig: HBCRB_verification} of Section VI. %the adopted first-order approximation exhibits a smaller average gap to the sampled worst-case HBCRB than the curvature-corrected reference over the tested PA-position uncertainty range.

Therefore, under Remark~5, the first-order approximate robust design problem associated with~\eqref{eq: formulation} is formulated as:
\begin{align}
&\underset{\textbf{W}_k,\ \bm{\tau}, \ \textbf{R}_s \bm{\succeq 0}, \ \textbf{A},\ \hat{x}^{\rm{TPA}}_{n},\ \hat{x}^{\rm{RPA}}_n, \ \textbf{Y}_{\ell}, \ \textbf{R}_x, \ t}{\text{minimize}} \ \ t \nonumber \\
\rm{s.t.}\ 
&({\rm C1}), ({\rm C2}), ({\rm C3})\hspace{-1.1mm}:\hspace{-0.7mm} \sum\nolimits_{k \in \mathcal{K}}\hspace{-0.5mm} \text{Tr}(\textbf{W}_k) + \text{Tr}(\textbf{R}_s)\hspace{-0.5mm}\leq\hspace{-0.5mm} P^{\max}\hspace{-0.5mm}, \nonumber \\
& ({\rm C4})\hspace{-1.1mm}:\hspace{-1mm} \sum\nolimits_{k \in \mathcal{K}}[\textbf{W}_{k}]_{n,n} + [\textbf{R}_s]_{n,n} \leq\hspace{-0.65mm} \tau_n P^{\max}_n\hspace{-0.5mm}, \forall n, \nonumber \\
& ({\rm C5}), \ ({\rm C6})\hspace{-1.1mm}:\hspace{-2.2mm} \underset{\Delta\textbf{h}_k \in \tilde{\mathcal{U}}_k}{\min} \hspace{-0.7mm} \Big[ \text{Tr}(\textbf{H}_k\textbf{W}_k) - \Gamma^{\rm Req}_{{\rm min},k} \sum_{i \neq k}\text{Tr}(\textbf{H}_k\textbf{W}_i) \Big] \nonumber \\
& \hspace{5em} \geq \Gamma^{\rm Req}_{{\rm min},k}\sigma_k^2, \, \forall k, \nonumber \\
&({\rm C7}), \ (\rm C8a)\hspace{-1.1mm}:\hspace{-0.5mm}
\left[\begin{smallmatrix}
\textbf A & \bm{\aleph}_{\bm{\vartheta}}^{1/2}\\
\bm{\aleph}_{\bm{\vartheta}}^{1/2} & \textbf J_{\rm lb}(\bm{\chi},\textbf{Y}_{\ell})
\end{smallmatrix}\right]
\bm{\succeq} \textbf 0,\  ({\rm C8b})\hspace{-1.1mm}:\hspace{-0.5mm} \text{Tr}(\textbf{A}) \le t, \nonumber \\
&({\rm C8c})\hspace{-1.1mm}:\hspace{-0.5mm} \textbf{Y}_{\ell} \succeq \textbf{F}_{\ell}(\chi), \ \textbf{Y}_{\ell} \succeq -\textbf{F}_{\ell}(\chi), \ \forall \ell \in \{1, \ldots, 2N\}, \nonumber \\
&({\rm C9})\hspace{-1.1mm}:\hspace{-0.8mm} \textbf{W}_k \bm{\succeq 0}, \forall k, \,
({\rm C10})\hspace{-1.1mm}:\hspace{-0.8mm} \text{Rank}(\textbf{W}_k) \le 1, \forall k, \nonumber \\
&({\rm C11})\hspace{-1.1mm}:\hspace{-0.8mm} \textbf{R}_x = \textbf{R}_s + \sum\nolimits_{k \in \mathcal{K}} \textbf{W}_k,
\label{eq: formulationT}
\end{align}
where $\textbf{A}, \textbf{Y}_{\ell} \in \mathbb{S}^{4}$ are slack variables, $\textbf{H}_k = (\hat{\textbf{h}}_k + \bm{\triangle} \textbf{h}_k) (\hat{\textbf{h}}_k + \bm{\triangle} \textbf{h}_k)^H$ and $\textbf{J}_{\rm lb}(\bm{\chi},\{\textbf{Y}_{\ell}\}) = \textbf{J}_{\vartheta}^{{\rm F},0} (\bm{\chi}) -{\sum}_{\ell = 1}^{2N} \bar{\xi}_{\ell}\textbf{Y}_{\ell}$ is the adopted first-order surrogate, with $\bar{\xi}_{\ell} = \xi_{\ell}^{\rm Tx}, \forall \ell = 1, ..., N$, and $\bar{\xi}_{\ell} = \xi_{\ell-N}^{\rm Rx}$, otherwise. 

Throughout the following expressions, the superscript $0$ denotes evaluation at the nominal PA positions, i.e., $\bm{\Psi}=\mathbf{0}$. To facilitate smooth relaxed-mode updates, the nominal likelihood matrix $\mathbf{J}^{\rm L,0}_{\bm\gamma\bm\gamma}(\bm\chi)$ follows~\eqref{eq: contour_pp} with $\mathbf{B}_{i,p}$, $\mathbf{T}_{\rm Rx}^{\rm D}\bm{\Sigma}_c^\dagger\mathbf{T}_{\rm Rx}^{\rm D}$, and $\mathbf{R}_{x}$ replaced by $\mathbf{B}_{i,p}^{0}$, $\mathbf{M}_{\rm c}^{0}(\bm{\chi})=\mathbf{T}_{\rm Rx}^{\rm D}[\bm{\Omega}_{\rm c}^{0}(\bm{\chi})]^{-1}\mathbf{T}_{\rm Rx}^{\rm D}$ in~\eqref{eq:omega_c_taylor}, and $\mathbf{T}_{\rm Tx}^{\rm D}\mathbf{R}_{x}\mathbf{T}_{\rm Tx}^{\rm D}$, respectively.
Under Remark~5, the PA-position sensitivity matrix $\textbf{F}_{\ell}(\bm{\chi})$ in constraint (C8c) is
\begin{align}
\left[ \textbf{F}_{\ell}(\bm{\chi}) \right]_{p,q}
&\hspace{-0.5mm}=\hspace{-0.4mm} 2\Re \Big\{ \sum\nolimits_{i=1}^{I} \hspace{-1mm} \operatorname{Tr}\hspace{-0.4mm} \Big(
\big(\dot{\textbf{B}}_{i,p,\ell}^{0}\big)^H
\textbf{M}_{\rm c}^{0}(\bm{\chi})
\textbf{B}_{i,q}^{0}
\textbf{T}_{\rm Tx}^{\rm D}\textbf{R}_x\textbf{T}_{\rm Tx}^{\rm D}
\nonumber\\
&\quad+
\big(\textbf{B}_{i,p}^{0}\big)^H
\textbf{M}_{\rm c}^{0}(\bm{\chi})
\dot{\textbf{B}}_{i,q,\ell}^{0}
\textbf{T}_{\rm Tx}^{\rm D}\textbf{R}_x\textbf{T}_{\rm Tx}^{\rm D}
\Big) \Big\},
\end{align}
where $\dot{\textbf{B}}_{i,p,\ell}^{0}=\left.\tfrac{\partial\textbf{B}_{i,p}}{\partial\Psi_\ell}\right|_{\bm{\Psi}=\bm{0}}$, $p,q\in \mathcal{P}_{\vartheta} \triangleq\{1,...,4\}$. Since $\gamma_4=H$ and $l_i$ is independent of the PA-position perturbations, the mixed height--PA-position derivative is
$\dot{\textbf{B}}_{i,4,\ell}^{0} =\left.\big(\tfrac{\sqrt{l_i}\partial^2\textbf{G}_i}{\partial\Psi_\ell\partial H} +\tfrac{1}{2\sqrt{l_i}}\tfrac{\partial l_i}{\partial H} \tfrac{\partial\textbf{G}_i}{\partial\Psi_\ell} \big)\right|_{\bm{\Psi}=\mathbf0}$.
For subsections on the lateral surface and horizontal top surface, $\tfrac{\partial l_i}{\partial H}=\tfrac{l_i}{H}$ and $0$, respectively, and the height derivatives of $\textbf G_i$ remain in both cases. %Thus, (C8c) bounds each signed first-order perturbation under the adopted approximation.
%%%%%%%%%%%%%%%%%%%%%%%%%%%%%%%%%%%
\vspace{-1.5em}
\section{PDD-Based Solution}
\vspace{-0.5em}
Problem~\eqref{eq: formulationT} is nonconvex due to the couplings discussed above. More importantly, each PA position jointly determines the path gain, the free-space and in-waveguide phase shifts, and the sensing responses and their uncertainty sensitivities, entangling the position-dependent mappings with the QoS and HBCRB constraints. To decouple these dependencies, we introduce auxiliary channel and sensing-response variables at the expense of non-linear consistency equalities coupling the variable blocks. In practice, directly penalizing these equalities may require large penalty parameters, leading to poor numerical conditioning. To address this issue, we adopt the PDD framework~\cite{shi2020penalty}, which combines AL multiplier updating with adaptive penalty control to progressively enforce consistency, while enabling tractable blockwise optimization. Specifically, the inner loop employs BSUM to update the waveguide-mode/transmit-covariance, auxiliary-response, and PA-position blocks via convex surrogates, while the outer loop updates the multipliers or the penalty parameter according to the consistency violations~\cite{omid2021low}. Hereafter, $(p)$, $(v)$, and $(v_i)$ index the outer PDD iterations, BSUM sweeps, and MM iterations within Block~$i$, respectively.

\vspace{-0.3em}
\subsection{Inner Block 1: Mode and Covariance Optimization}
\vspace{-0.3em}
For fixed inner Blocks 2 and 3, the Block-1 problem with $\bm\chi_1\triangleq\{\bm\tau,\{\mathbf W_k\}_{k\in\mathcal K}, \mathbf R_s,\mathbf R_x\}$ is
\begin{align}
\underset{\substack{\bm\tau,\{\mathbf W_k\}_{k\in\mathcal K},\mathbf R_s\succeq\mathbf0,\mathbf R_x,\\
\mathbf A,\{\mathbf Y_\ell\}_{\ell=1}^{2N},t}}
{\operatorname{minimize}}\quad&t
\quad\mathrm{s.t.}\quad({\rm C3})-({\rm C11}).
\label{eq:PDD_B1}
\end{align}
Introducing the slack variables $\mathbf Z_{\vartheta}\in\mathbb S_+^4$ and $\mathbf Z_{\rm E}\in\mathbb S^{P_\gamma}$ with $P_\gamma\triangleq4+2Q$, and defining $\overline{\mathbf Z}_{\vartheta}\triangleq \text{blkdiag}(\mathbf Z_{\vartheta}+\sum_{\ell=1}^{2N}\bar\xi_\ell\mathbf Y_\ell,\mathbf 0_{2Q})$ and $\bm\Pi_{\gamma}\triangleq\text{blkdiag}(\bm\Pi_{\bm\vartheta},\bm\Pi_{\bm\kappa})$, $({\rm C8a})$ is equivalent to
\begin{align}
(\overline{\rm C8a})\!:\hspace{-0.5mm}&
\left[\begin{smallmatrix} \mathbf A & \bm\aleph_{\vartheta}^{1/2}\\ \bm\aleph_{\vartheta}^{1/2} & \mathbf Z_{\vartheta}
\end{smallmatrix}\right]\succeq\mathbf0,\nonumber\\
({\rm C12a})\!:& \mathbf Z_{\rm E}+\bm\Pi_{\gamma}-\overline{\mathbf Z}_{\vartheta}\succeq\mathbf0, \ 
(\overline{\rm C12b})\!:
\mathbf Z_{\rm E}\preceq\mathcal J_{\mathbf B}(\bm\Xi).
\label{eq:PDD_C12}
\end{align}
%where $\mathcal J_{\mathbf B}$ is affine in the lift defined below.
To decouple the mode-dependent terms and normalize the sensing-noise inverse, we introduce slack variables $\mathbf T_{\rm Tx},\mathbf T_{\rm Rx}\in\mathbb S^N$, $\mathbf S_{\rm C13}\in\mathbb H_+^N$, and $\bm\zeta,\mathbf u,\mathbf m\in\mathbb R_+^N$. For $\varpi_n\triangleq[\mathbf T_{\rm Rx}]_{n,n}$, $\nu_{\rm vir}\triangleq\sigma_{\rm vir}^2/\sigma_s^2$, $\bm\Xi\triangleq\mathbf m\textbf{s}_{\rm C13}^\top$, $\textbf{s}_{\rm C13} \triangleq \text{hvec}(\textbf{S}_{\rm C13})$, and $\underline\zeta\triangleq\min_{0\leq a\leq1}[(1-a)^2+\nu_{\rm vir}a]>0$, the coupled quantities in $(\overline{\rm C12b})$ and (C8c) are equivalent to
\begin{align}
({\rm C13})\!:&\mathbf S_{\rm C13}=\mathbf T_{\rm Tx}\odot\mathbf R_x, \ 
({\rm C14})\!:\zeta_n=\varpi_n+\nu_{\rm vir}\tau_n, \forall n, \nonumber\\
({\rm C15})\!:&\zeta_nu_n=1, \ ({\rm C16})\!:m_n=\varpi_nu_n, \forall n, \nonumber\\
({\rm C17}): &\bm\Xi = \textbf{m} \textbf{s}_{\rm C13}^\top, \ ({\rm C18})\!:\mathbf T_{\rm Tx}\hspace{-0.8mm}=\hspace{-0.5mm}\bm\tau\bm\tau^{\hspace{-0.5mm}\top}\hspace{-0.9mm}, \nonumber\\ 
({\rm C19})\!:&\hspace{-0.7mm} \mathbf T_{\rm Rx}\hspace{-0.7mm}=\hspace{-0.7mm}\mathbf1\mathbf1^{\hspace{-0.85mm}\top} \hspace{-1.25mm}-\hspace{-0.7mm} \mathbf1\bm\tau^{\hspace{-0.8mm}\top} \hspace{-1.3mm} -\hspace{-0.7mm}\bm\tau\mathbf1^{\hspace{-0.8mm}\top}\hspace{-1.1mm}+\hspace{-1mm}\mathbf T_{\rm Tx},
\label{eq:PDD_mode_chain}
\end{align}
%At exact lifts, $\bm{\Omega}_c^0=\sigma_s^2\operatorname{diag}(\bm\zeta)$, $(\bm{\Omega}_c^0)^{-1}=\sigma_s^{-2}\text{diag}(\mathbf u)$, and $\mathbf M_c^0=\sigma_s^{-2}\text{diag}(\mathbf m)$.
such that $M_c^0=\sigma_s^{-2}\text{diag}(\mathbf m)$ at exact lifts.
 
Let $\mathbf e_n$ denote the $n$-th canonical basis vector of $\mathbb R^N$, and define $\mathbf K^{\rm J}_{p,q},\mathbf K^{\rm F}_{\ell,p,q}\in\mathbb R^{N\times N^2}$ row-wise as $[\mathbf K^{\rm J}_{p,q}]_{n,:}\triangleq\text{hvec}\big(\text{Herm}\big\{\sum_{i=1}^{I}(\mathbf B^0_{i,p})^H\mathbf e_n\mathbf e_n^{\top}\mathbf B^0_{i,q}\big\}\big)^{\top}$ and $[\mathbf K^{\rm F}_{\ell,p,q}]_{n,:}\triangleq\text{hvec}\big(\text{Herm}\big\{\sum_{i=1}^{I}(\dot{\mathbf B}^0_{i,p,\ell})^H\mathbf e_n\mathbf e_n^{\top}\mathbf B^0_{i,q}\big\}\big)^{\top}$. Then, the affine maps $[\mathcal J_{\mathbf B}(\bm\Xi)]_{p,q}\triangleq\frac{2}{\sigma_s^2}\langle\mathbf K^{\rm J}_{p,q},\bm\Xi\rangle_F$, $p,q\in\mathcal P$, and $[\mathcal F^{\rm o}_{\ell,\mathbf B}(\bm\Xi)]_{p,q}\triangleq\tfrac{2}{\sigma_s^2}\langle\mathbf K^{\rm F}_{\ell,p,q},\bm\Xi\rangle_F$, $p,q\in\mathcal P_{\vartheta}$, recover the nominal likelihood FIM and the one-sided direct sensitivity, respectively. Under Remark~5, (C8c) is thus equivalent to
\begin{align}
({\rm C20})\!:\quad
\Big[\begin{smallmatrix}\mathbf Y_\ell&\mathcal F_{\ell,\mathbf B}(\bm\Xi)\\ \mathcal F_{\ell,\mathbf B}(\bm\Xi)&\mathbf Y_\ell\end{smallmatrix}\Big]\succeq\mathbf0,
\quad\forall\ell,
\label{eq:PDD_C20}
\end{align}
where $\mathcal F_{\ell,\mathbf B}(\bm\Xi) \triangleq\mathcal F_{\ell,\mathbf B}^{\rm o}(\bm\Xi) +[\mathcal F_{\ell,\mathbf B}^{\rm o}(\bm\Xi)]^{\top}$. We introduce the following lemma to deal with the bilinear equality constraints.

\vspace{-1mm}
\begin{lemma}%[Two-gap bilinear transformation~\cite{blockage,wu2025globally}]
For $\mathbf B\in\mathbb C^{M\times P}$, $\mathbf C\in\mathbb C^{M\times L}$, and $\mathbf D\in\mathbb C^{L\times P}$, $\mathbf B=\mathbf C\mathbf D$ holds if and only if there exist $\mathbf E\in\mathbb H_+^M$ and $\mathbf F\in\mathbb H_+^P$ satisfying~\cite{blockage,wu2025globally}
\begin{align}
&\mathcal L_m^{\rm U}: \Big[\begin{smallmatrix}\mathbf E&\mathbf B&\mathbf C\\ \mathbf B^H&\mathbf F&\mathbf D^H\\ \mathbf C^H&\mathbf D&\mathbf I_L\end{smallmatrix}\Big]\succeq\mathbf0, \nonumber \\
&\mathcal L_m^{\rm D}: \operatorname{Tr}(\mathbf E)-\|\mathbf C\|_F^2
+\operatorname{Tr}(\mathbf F)-\|\mathbf D\|_F^2\leq0.
\label{eq:PDD_matrix_bilinear}
\end{align}
These conditions are denoted by $\mathcal L_m^{\rm U}(\mathbf B,\mathbf C,\mathbf D;\mathbf E,\mathbf F)$ and $\mathcal L_m^{\rm D}(\mathbf C,\mathbf D;\mathbf E,\mathbf F)$, with scalar counterparts $\mathcal L_s^{\rm U}(b,c,d;e,f)$ and $\mathcal L_s^{\rm D}(c,d;e,f)$ for $M=P=L=1$, respectively.
\end{lemma}
\vspace{-1mm}
 
Let $\mathcal I_{\triangle}\triangleq\{(m,n):1\leq m\leq n\leq N\}$, $a_{m,n}\triangleq[\mathbf S_{\rm C13}]_{m,n}$, $\varsigma_{m,n}\triangleq[\mathbf T_{\rm Tx}]_{m,n}$, and $\varrho_{m,n}\triangleq[\mathbf R_x]_{m,n}$. Applying Lemma~2 to $({\rm C13})$, $({\rm C15})$-$({\rm C17})$, and lifting $({\rm C18})$ yields
\begin{align}
({\rm C13a})\hspace{-1.1mm}:& \mathcal L_s^{\rm U}(a_{m,n},\varsigma_{m,n},\varrho_{m,n};e_{m,n}^{13},f_{m,n}^{13}), (m,n)\in\mathcal I_{\triangle},\nonumber\\
%({\rm C13b})\hspace{-1.1mm}:& \mathcal L_s^{\rm D}(\varsigma_{m,n},\varrho_{m,n};e_{m,n}^{13},f_{m,n}^{13}), (m,n)\in\mathcal I_{\triangle},\nonumber\\
({\rm C15a})\hspace{-1.1mm}:&\mathcal L_s^{\rm U}(1,\zeta_n,u_n;e_n^{15},f_n^{15}), \forall n,\nonumber\\
%({\rm C15b})\hspace{-1.1mm}:&\mathcal L_s^{\rm D}(\zeta_n,u_n;e_n^{15},f_n^{15}), \forall n,\nonumber\\
({\rm C16a})\hspace{-1.1mm}:& \mathcal L_s^{\rm U}(m_n,\varpi_n,u_n;e_n^{16},f_n^{16}), \forall n,\nonumber\\
%({\rm C16b})\hspace{-1.1mm}:& \mathcal L_s^{\rm D}(\varpi_n,u_n;e_n^{16},f_n^{16}), \forall n,\nonumber\\
({\rm C17a})\hspace{-1.1mm}:& \mathcal L_m^{\rm U}(\bm\Xi,\mathbf m,\textbf{s}_{\rm C13}^{\hspace{-0.8mm} \top};\mathbf E_{\Xi},\mathbf F_{\Xi}),  \nonumber\\
%({\rm C17b})\hspace{-1.1mm} \hspace{-1mm}\mathcal L_m^{\rm D}(\mathbf m,\mathbf s^{\hspace{-1mm}\top} \hspace{-1mm};\mathbf E_{\Xi},\mathbf F_{\Xi}),\nonumber\\
({\rm C17c})\hspace{-1.1mm}:&
\mathbf S_n^{\Xi}\triangleq\operatorname{hvec}^{-1}([\bm\Xi]_{n,:}^{\top})\succeq\mathbf0,
 n\in\mathcal N,\nonumber\\
({\rm C18a})\hspace{-1.1mm}:&
\hspace{-1mm}\left[\begin{smallmatrix}\mathbf T_{\rm Tx}&\bm\tau\\\bm\tau^{\top}&1\end{smallmatrix}\right]\succeq\mathbf0, \ 
({\rm C18b})\hspace{-1.1mm}
\operatorname{Tr}(\mathbf T_{\rm Tx})-\|\bm\tau\|_2^2\leq0,
\label{eq:PDD_lifted_equalities}
\end{align}
and the lower conditions $({\rm C13b})$, $({\rm C15b})$--$({\rm C17b})$, i.e., $\mathcal L_s^{\rm D}$ or $\mathcal L_m^{\rm D}$ with the same arguments except the first. Slack variables $e^{13},f^{13},e^{15},f^{15},e^{16},f^{16}$ are entrywise nonnegative, and the matrix lifting slack variables  satisfy $\mathbf E_{\Xi}\in\mathbb S_+^N$ and $\mathbf F_{\Xi}\in\mathbb S_+^{N^2}$. %The shared LMI in (C17a) has dimension $N+N^2+1$, independent of $I$. 
%\textcolor{red}{Constraint (C17c) is affine in $\bm\Xi$ and is redundant at any exact point, where $\mathbf S_n^{\Xi}=m_n\mathbf S_{\rm C13}\succeq\mathbf0$; it is retained so that the same positive semidefinite factorization of $\mathcal J_{\mathbf B}$ and $\mathcal F_{\ell,\mathbf B}$ remains available to Block~2 at a finite exactness tolerance. Constraint (C18a) requires no separate certificate, since $\mathbf T_{\rm Tx}\succeq\bm\tau\bm\tau^{\top}$ follows directly from its Schur complement and $({\rm C18b})$ measures the remaining gap.}
 
Moreover, $({\rm C7})$ is equivalent to~\cite{zhao2026Energy, yu2021irs}
\begin{align}
({\rm C7a})\hspace{-1.2mm}:&R_{\tau}(\hspace{-0.3mm}\bm\tau\hspace{-0.3mm}) \hspace{-1.1mm}\mathrel{\triangleq} \hspace{-1.5mm}\sum_{n\in\mathcal N}\hspace{-0.5mm} (\hspace{-0.3mm}\tau_n\hspace{-0.9mm}-\hspace{-0.5mm}\tau_n^2\hspace{-0.2mm}) \hspace{-0.5mm}\leq \hspace{-0.5mm}0,  
({\rm C7b})\hspace{-1.2mm}: 0 \hspace{-0.5mm}\leq\hspace{-0.5mm} \tau_n \hspace{-0.5mm}\leq \hspace{-0.5mm}1 , \forall n. %\nonumber \\
%(\overline{\rm C10})\!: &\mathcal{G} (\textbf{W}_k) \triangleq \text{Tr}(\textbf{W}_k) - ||\textbf{W}_k||_2 \le 0, \forall k.
\label{eq:PDD_binary}
\end{align}
To simplify the notation, we define $\bar r_s(c,d;e,f)\triangleq e-|c|^2+f-|d|^2$, $\bar r_m(\mathbf C,\mathbf D;\mathbf E,\mathbf F)\triangleq \operatorname{Tr}(\mathbf E)-\|\mathbf C\|_F^2 +\operatorname{Tr}(\mathbf F)-\|\mathbf D\|_F^2$, and $r_{18}(\mathbf T_{\rm Tx},\bm\tau) \triangleq \operatorname{Tr}(\mathbf T_{\rm Tx})-\|\bm\tau\|_2^2$, %and $\Gamma_{\rm W} \triangleq \sum_{k \in \mathcal{K}}\mathcal{G}(\textbf{W}_k)$, 
such that the penalty function can be written as
\begin{align}
\Gamma_{\hspace{-0.8mm}\rm C}\hspace{-1.1mm}\triangleq{}&\hspace{-1.4mm}
\hspace{-5mm}\sum_{(m\hspace{-0.15mm},n)\in\mathcal I_{\triangle}} \hspace{-4.8mm}
\bar r_{\hspace{-0.7mm}s}\hspace{-0.5mm}(\hspace{-0.7mm}\varsigma_{\hspace{-0.1mm}m\hspace{-0.15mm},n}\hspace{-0.35mm},\hspace{-0.6mm}\varrho_{\hspace{-0.15mm}m\hspace{-0.15mm},n}\hspace{-0.4mm};\hspace{-0.55mm}e_{\hspace{-0.15mm}m\hspace{-0.15mm},n}^{13}\hspace{-0.3mm},\hspace{-0.7mm}f_{\hspace{-0.3mm}m\hspace{-0.15mm},n}^{13}\hspace{-0.3mm}) \hspace{-0.8mm}+\hspace{-0.6mm}\bar r_{\hspace{-0.7mm}m}\hspace{-0.5mm}(\hspace{-0.4mm}\mathbf m\hspace{-0.2mm}, \hspace{-0.4mm} \textbf{s}_{\rm \hspace{-0.2mm}C\hspace{-0.3mm}1\hspace{-0.3mm}3}^{\hspace{-0.75mm}\top}\hspace{-0.3mm}; \hspace{-0.5mm}\mathbf E_{\Xi}\hspace{-0.2mm}, \hspace{-0.4mm}\mathbf F_{\hspace{-0.3mm}\Xi}\hspace{-0.3mm}) \hspace{-0.8mm}+\hspace{-0.5mm}r_{\hspace{-0.3mm}18}\hspace{-0.15mm}(\hspace{-0.35mm}\mathbf T_{\hspace{-0.3mm}\rm Tx}\hspace{-0.3mm},\hspace{-0.5mm}\bm\tau\hspace{-0.5mm}) \nonumber\\
&\hspace{-4mm}+\hspace{-1.5mm}\sum\nolimits_{n\in\mathcal N} \hspace{-1mm} \big[\bar r_{\hspace{-0.5mm}s}\hspace{-0.5mm}(\hspace{-0.5mm}\zeta_n,u_n;e_n^{15},f_n^{15})
\hspace{-0.8mm}+\hspace{-0.8mm}\bar r_s(\varpi_n,u_n;e_n^{16},f_n^{16})\big] .
\label{eq:PDD_GammaC}
\end{align}
Under the upper LMIs, $\Gamma_{\rm C}\geq0$, and $\Gamma_{\rm C}=0$ ensures that all Block-1 bilinear identities are satisfied. %In implementation, each residual group is divided by a fixed positive reference scale; this does not change its zero set.

Since constraints $({\rm C7a})$, % $(\overline{\rm{C10}})$,
$({\rm C13b})$, $({\rm C15b})$, $({\rm C16b})$, $({\rm C17b})$, and $({\rm C18b})$ are nonconvex due to their difference-of-convex (D.C.) structure, we adopt the penalty method to move their nonnegative residuals $R_{\tau}$ and $\Gamma_{\rm C}$ into the objective~\cite{shi2020penalty}.
Let $\mathbf z_1\triangleq\big\{\bm\chi_1,\mathbf A,\{\mathbf Y_\ell\}_{\ell=1}^{2N},t,\allowbreak\mathbf Z_{\vartheta},\allowbreak \mathbf Z_{\rm E}, \allowbreak \mathbf T_{\rm Tx},\mathbf T_{\rm Rx},\mathbf S_{\rm C13},\bm\zeta,\mathbf u,\mathbf m,\bm\Xi,\mathbf E_{\Xi},\mathbf F_{\Xi},\allowbreak\{e_{m,n}^{13},f_{m,n}^{13}\}_{(m,n)\in\mathcal I_{\triangle}},\allowbreak\{e_n^{15},f_n^{15},e_n^{16},f_n^{16}\}_{n\in\mathcal N}\big\}$ collect Block-1 variables. Then, the penalized Block-1 problem is given by
\begin{align}
&\underset{\mathbf z_1}{\operatorname{minimize}}\quad
 t+\rho_1\big[R_{\tau}(\bm\tau)+\Gamma_{\rm C}\big]\nonumber\\
\mathrm{s.t.}\quad&({\rm C3})-({\rm C6}),\ ({\rm C7b}),\ (\overline{\rm C8a}),\ ({\rm C8b}),\ ({\rm C9})-({\rm C11}),\nonumber\\
&({\rm C12a}),\ (\overline{\rm C12b}),\ ({\rm C13a}),\ ({\rm C14}),\ ({\rm C15a}),\ ({\rm C16a}),\nonumber\\
&({\rm C17a}),\ ({\rm C17c}),\ ({\rm C18a}),\ ({\rm C19}),\ ({\rm C20}),
\label{eq:PDD_B1_DS}
\end{align}
which is equivalent to problem~\eqref{eq:PDD_B1} for a sufficiently large penalty factor, i.e., $\rho_1 \rightarrow \infty$~\cite{blockage,yu2021irs}. To handle $({\rm C6})$,
% \vspace{-0.5em}
% \begin{lemma}%[Standard S-procedure~\cite{hu2021robust}] 
% Let $f_m(\mathbf x)=\mathbf x^H\mathbf C_m\mathbf x+2\Re\{\mathbf c_m^H\mathbf x\}+q_m,  m\in\{1,2\}$, where $\mathbf C_m\in\mathbb H^N$, $\mathbf c_m\in\mathbb C^N$, and $q_m\in\mathbb R$. If some $\overline{\mathbf x}$ satisfies $f_1(\overline{\mathbf x})<0$, then $f_1(\mathbf x)\leq0\Rightarrow f_2(\mathbf x)\geq0$ if and only if there exists $\delta\geq0$ such that~\cite{hu2021robust}
% \begin{align}
% \delta\begin{bmatrix}\mathbf C_1&\mathbf c_1\\\mathbf c_1^H&q_1\end{bmatrix}
% +\begin{bmatrix}\mathbf C_2&\mathbf c_2\\\mathbf c_2^H&q_2\end{bmatrix}\succeq\mathbf0.
% \end{align}
% \end{lemma}
% \vspace{-0.5em}
we define $\overline{\mathbf W}_k\triangleq\mathbf W_k-\Gamma_{{\rm min},k}^{\rm Req}\sum_{i\neq k}\mathbf W_i$ and introduce the slack variable $\delta_k^{\rm C6}$. The S-procedure equivalently transforms $({\rm C6})$ into the affine LMIs~\cite{hu2021robust, blockage}
\begin{align}
({\rm C6a})\!:&
\left[\begin{smallmatrix}
\overline{\mathbf W}_k+\delta_k^{\rm C6}\mathbf I_N & \overline{\mathbf W}_k\widehat{\mathbf h}_k\\
\widehat{\mathbf h}_k^H\overline{\mathbf W}_k & \widehat{\mathbf h}_k^H\overline{\mathbf W}_k\widehat{\mathbf h}_k-\Gamma_{{\rm min},k}^{\rm Req}\sigma_k^2-\delta_k^{\rm C6}\widetilde\xi_k^2
\end{smallmatrix}\right]\succeq\mathbf0,
\forall k,\nonumber\\
({\rm C6b})\!:&\delta_k^{\rm C6}\geq0,\forall k.
\label{eq:PDD_C6_Sproc}
\end{align}
For the nonconvex D.C. residuals, we apply MM based on a first-order Taylor expansion~\cite{blockage}, while the respective convex subsets at the $v_1$-th MM are
\begin{align}
\widehat r_{18}^{(v_1)}
&\triangleq\operatorname{Tr}(\mathbf T_{\rm Tx})
-2(\bm\tau^{(v_1)})^{\top}\bm\tau+\|\bm\tau^{(v_1)}\|_2^2,\nonumber\\
\widehat R_{\tau}^{(v_1)}(\bm\tau)
&\triangleq\sum_{n\in\mathcal N}
\Big[(1-2\tau_n^{(v_1)})\tau_n+(\tau_n^{(v_1)})^2\Big],\nonumber\\
\widehat{\bar r}_s^{(v_1)}(c,d;e,f)
&\triangleq e-2c^{(v_1)}c+(c^{(v_1)})^2
+f\nonumber \\
&\hspace{2mm}-2\Re\{(d^{(v_1)})^*d\}+|d^{(v_1)}|^2,\nonumber\\
\widehat{\bar r}_m^{(v_1)}\hspace{-0.5mm}(\mathbf C,\mathbf D;\mathbf E,\mathbf F)\hspace{-0.5mm}
&\triangleq -2\Re\{\operatorname{Tr}[(\mathbf C^{(v_1)})^H\mathbf C] \hspace{-0.5mm}+\hspace{-0.5mm} \operatorname{Tr}[(\mathbf D^{(v_1)})^H\mathbf D]\}\nonumber\\
&\hspace{2mm}+ \hspace{-0.5mm}\operatorname{Tr}(\mathbf F)
\hspace{-0.5mm}+\hspace{-0.5mm}\|\mathbf D^{(v_1)}\|_F^2 \hspace{-0.8mm}+\hspace{-0.8mm} \|\mathbf C^{(v_1)}\|_F^2+\operatorname{Tr}(\mathbf E),\nonumber\\
%\hat{\mathcal{G}}^{(v_1)}(\textbf{W}_k) &\triangleq \text{Tr} (\textbf{W}_k) - (\hat{\textbf{u}}^{(v_1)})^H\textbf{W}_k\hat{\textbf{u}}^{(v_1)}, \nonumber \\
-\tau_n^2&\leq-2\tau_n^{(v_1)}\tau_n+(\tau_n^{(v_1)})^2.
\label{eq:PDD_MM_majorizers}
\end{align}
%where $\hat{\textbf{u}}_k$ is a unit dominant eigenvector of $\textbf{W}_k^{(v_1)}$. Imposing the majorized condition $\widehat g_k^{(v_1)}(\textbf W_k)\le0$ gives $(\overline{\overline{\rm C10}})\Rightarrow(\overline{\rm C10})$. 
Let $\widehat\Gamma_{\rm C}^{(v_1)}$ collect the majorized lifting residuals in~\eqref{eq:PDD_MM_majorizers}; after applying SDR, the $(v_1+1)$-th Block-1 update solves
\begin{align}
& \underset{\mathbf z_1, \{\delta_k^{\rm C6}\}_{k \in \mathcal{K}}}{\operatorname{minimize}}\quad
 t+\rho_1\Big[\widehat R_{\tau}^{(v_1)}(\bm\tau)
 +\widehat\Gamma_{\rm C}^{(v_1)}\Big]\nonumber\\
\mathrm{s.t.}\ &({\rm C3})-({\rm C5}), ({\rm C6a}), ({\rm C6b}), ({\rm C7b}), (\overline{\rm C8a}), ({\rm C8b}), ({\rm C9}),\nonumber\\
&(\cancel{\rm C10}), ({\rm C11}), ({\rm C12a}), (\overline{\rm C12b}),({\rm C13a}), ({\rm C14}), ({\rm C15a}),\nonumber\\
& ({\rm C16a}), ({\rm C17a}), ({\rm C17c}), ({\rm C18a}), ({\rm C19}), ({\rm C20}). 
\label{eq:PDD_B1_F}
\end{align}
Hence, problem~\eqref{eq:PDD_B1_F} is convex and can be solved by standard numerical convex solvers to obtain a feasible MM update of~\eqref{eq:PDD_B1}. The following theorem establishes the tightness of the SDR, i.e., the relaxation of the rank-one constraint $({\rm C10})$.
\vspace{-1.7em}
\begin{theorem}
For $\Gamma^{\rm Req}_{\min,k}, \widetilde\xi_k>0, \forall k$, and $P^{\max} > 0$, if the problem in~\eqref{eq:PDD_B1_F} is feasible, there exists an optimal beamforming matrix $\mathbf W_k^\star$ with ${\rm Rank}(\mathbf W_k^\star)\leq1$. 
\end{theorem}
\vspace{-0.9em}
\begin{proof}
Please refer to Appendix B.
\end{proof}
\vspace{-1em}
%%%%%%%%%%%%%%%%%%%%%%%%%%%%%%%%%%%%%%%%%%%%%%%%%%%%%%%%%%%%%%%%%%%%%%%%%% Second iteration %%%%%%%%%%%%%%%%%%%%%%
\subsection{Inner Block 2: Channel and Sensing Updates}
For fixed Block-1, the remaining subproblem is
\begin{align}\label{eq:B2_PA_subproblem}
\underset{\substack{\widehat{\mathbf x},\mathbf A, \{\mathbf Y_\ell\}_{\ell=1}^{2N},t}}{\operatorname{minimize}} \   t \ \
\mathrm{s.t.} ({\rm C1}), ({\rm C2}), ({\rm C6}),({\rm C8a})\text{--}({\rm C8c}),
\end{align}
where $\widehat{\mathbf x} = \{\widehat{\mathbf x}^{\rm TPA},\widehat{\mathbf x}^{\rm RPA}\}$. Blocks~2 and~3 handle this subproblem jointly through PDD: Block~2 updates responses, radii and sensing bounds, while Block~3 updates geometry, and their consistency equalities enter the common AL. We first decouple the communication channel by introducing the auxiliary path-gain and phase variables $b_{n,k}^{\rm pl}\geq0$ and $c_{n,k}^{\rm ph}\in\mathbb C$ along with the PA--user distance $\widetilde r_{n,k}>0$ and combined free-space/in-waveguide phase $\theta_{n,k}^{\rm C}\in\mathbb R$, respectively, as:
\begin{align}\label{eq:B2_C23b}
({\rm C21})\!:& \widehat h_{n,k}=b_{n,k}^{\rm pl}c_{n,k}^{\rm ph}, \forall n,k, \nonumber \\
({\rm C22a})\!:& \widetilde r_{n,k}^{\,2}-(x_k-\widehat x_n^{\rm TPA})^2-(y_k-D_n)^2-d^2=0,\nonumber \\
({\rm C22b})\!:& b_{n,k}^{\rm pl}\widetilde r_{n,k}-\sqrt\eta=0, \
({\rm C22c})\!: b_{n,k}^{\rm pl}\geq0, \forall n,k, \nonumber \\
({\rm C23a})\!:& \theta_{n,k}^{\rm C}=\tfrac{2\pi}{\lambda}\widetilde r_{n,k}+\tfrac{2\pi}{\lambda_g}\widehat x_n^{\rm TPA}, \nonumber \\
({\rm C23b})\!:& c_{n,k}^{\rm ph}-e^{j\theta_{n,k}^{\rm C}}=0,\forall n,k.
\end{align}
\label{eq:B2_C23b}
Define $\bm\chi_{3}\triangleq\operatorname{col}\big\{\widehat{\mathbf x},\{\widetilde r_{n,k}, \theta_{n,k}^{\rm C}\}_{n\in\mathcal N,k\in\mathcal K}\big\}\in\mathbb R^{2N+2NK}$ as the variable set of Block 3, which retains $({\rm C23a})$ explicitly, whereas constraints $({\rm C22a})$, $({\rm C22b})$, and $({\rm C23b})$ enter the common PDD residual. The remaining geometry equalities and sensing-copy constraints enter PDD, as
\begin{align}\label{eq:B2_sensing_consistency}
({\rm C24})\!: & \mathbf B_{i,p}^{0}-\mathbf B_{i,p}^{0}(\widehat{\mathbf x})=\mathbf0,\forall i,\ p\in\mathcal P, \nonumber \\
({\rm C25})\!: & \dot{\mathbf B}_{i,p,\ell}^{0}-\dot{\mathbf B}_{i,p,\ell}^{0}(\widehat{\mathbf x})=\mathbf0,\forall i,\ p\in\mathcal P_\vartheta, \ell,
\end{align}
where the variable set of Block 2 is defined as $\bm\chi_2\triangleq\{\{\widehat{\mathbf h}_k, \widetilde{\xi}_k\}_{k\in\mathcal K},\allowbreak\{b_{n,k}^{\rm pl},c_{n,k}^{\rm ph}\}_{n,k},\allowbreak\{\mathbf B_{i,p}^{0}\}_{i,p},\allowbreak\{\dot{\mathbf B}_{i,p,\ell}^{0}\}_{i,p,\ell}\}$. 
To enable smooth PA-position updates along $\hat r_{n,k}\ge d>\xi^{\rm Tx}_n$, we adopt the conservative radius $\widetilde\xi_k$, as
\begin{align}
({\rm C26a})\!:& c_k^{\rm C26a}\triangleq \widetilde\xi_k -\widetilde\xi_k(\widehat{\mathbf x}^{\rm TPA})=0, \forall k, \nonumber \\
({\rm C26b})\!:& \widetilde\xi_k\geq0,\forall k,
\end{align}
where $\bar g_{n,k}^{\rm cpl} =\frac{2\pi}{\lambda} \left[r_{n,k}(\widehat x_n^{\rm TPA}+\xi_n^{\rm Tx}) -\widehat r_{n,k}\right] +\frac{2\pi}{\lambda_g}\xi_n^{\rm Tx}$ and $\widetilde\xi_k(\widehat{\mathbf x}^{\rm TPA}) \triangleq \Big\{\underset{n\in\mathcal N}{\sum}\eta\Big[ \tfrac{(\xi_n^{\rm Tx})^2} {\widehat r_{n,k}^{\,2} (\widehat r_{n,k}-\xi_n^{\rm Tx})^2} +\tfrac{(\bar g_{n,k}^{\rm cpl})^2} {\widehat r_{n,k} (\widehat r_{n,k}-\xi_n^{\rm Tx})} \Big]\Big\}^{1/2}$. Since the combined phase is increasing and convex, $\bar g_{n,k}^{\rm cpl}$ is its maximum absolute excursion. Using $|r_{n,k}(x+\delta)-r_{n,k}(x)|\le|\delta|$ and $2(1-\cos g)\le g^2$, the radius $\widetilde\xi_k(\widehat{\mathbf x}^{\rm TPA})$ remains conservative to~\eqref{eq: BateError}, without any small-phase approximation.

Denoting the left-hand sides of $({\rm C22a})$, $({\rm C22b})$, $({\rm C23b})$, $({\rm C24})$, $({\rm C25})$, and $({\rm C26a})$ by $c_{n,k}^{\rm C22a}$, $c_{n,k}^{\rm C22b}$, $c_{n,k}^{\rm C23b}$, $\Delta\mathbf B_{i,p}^{0}$, $\Delta\dot{\mathbf B}_{i,p,\ell}^{0}$, and $c_{k}^{\rm C26a}$, respectively, we equivalently express these equalities as $\mathbf c_2=\mathbf 0$, where
\begin{align}\label{eq:B2_c2}
\mathbf c_2\triangleq\operatorname{col}\Big\{&\{c_{n,k}^{\rm C22a}, c_{n,k}^{\rm C22b}, \operatorname{vec}_{\mathbb R}(c_{n,k}^{\rm C23b})\}_{n,k}, \{\operatorname{vec}_{\mathbb R}(\Delta\mathbf B_{i,p}^{0})\}_{i,p}, \nonumber \\
&\{\operatorname{vec}_{\mathbb R}(\Delta\dot{\mathbf B}_{i,p,\ell}^{0})\}_{i,p,\ell}, \{c_{k}^{\rm C26a}\}_{k \in \mathcal{K}}\Big\}.
\end{align}
\label{eq:B2_c2}
To tackle the quadratic dependence on the nominal channel in $({\rm C6a})$, we introduce the slack variables $\upsilon_k^{\rm C6}\in\mathbb R$, and equivalently split the constraint into
\begin{align}
(\widetilde{\rm C6aa})\!: & \Big[\begin{smallmatrix}\overline{\mathbf W}_k+\delta_k^{\rm C6}\mathbf I_N&\overline{\mathbf W}_k\widehat{\mathbf h}_k\\ \widehat{\mathbf h}_k^H\overline{\mathbf W}_k&\upsilon_k^{\rm C6}\end{smallmatrix}\Big]\succeq\mathbf0,\forall k, \nonumber \\
(\widetilde{\rm C6ab})\!: & \upsilon_k^{\rm C6}\leq\widehat{\mathbf h}_k^H\overline{\mathbf W}_k\widehat{\mathbf h}_k-\Gamma_{{\rm min},k}^{\rm Req}\sigma_k^2-\delta_k^{\rm C6}\widetilde{\xi}_k^2,\forall k.\label{eq:B2_C6_2}
\end{align}

We reformulate sensing constraints using $\mathcal B\triangleq\{\mathbf B_{i,p}^{0}\}_{i,p}$,  $\dot{\mathcal B}\triangleq\{\dot{\mathbf B}_{i,p,\ell}^{0}\}_{i,p,\ell}$, and fixed $\mathbf S_n^\Xi=\operatorname{hvec}^{-1}([\bm\Xi]_{n,:}^{\top})\succeq\mathbf0$ from $({\rm C17c})$. Grouping the nominal FIM terms by waveguide and subsection gives the real-valued factor $\widetilde{\mathbf X}_{\rm J}(\mathcal B)\triangleq [\Re\{\mathbf X_{\rm J}\}^{\top},\Im\{\mathbf X_{\rm J}\}^{\top}]^{\top}$ and $\mathbf X_{\rm J}\triangleq\frac1{\sigma_s}\operatorname{col}_{n=1}^{N}\Big\{\big[\mathbf I_I\otimes(\mathbf S_n^\Xi)^{1/2}\big]\mathbf Q_n\Big\}$, where $\mathbf Q_n\triangleq[\mathbf r_{n,1},\ldots,\mathbf r_{n,P_\gamma}]$, $\mathbf r_{n,p}\triangleq\operatorname{col}_{i=1}^{I}\{(\mathbf B_{i,p}^{0})^H\mathbf e_n\}$, and $\mathbf e_n$ is the $n$-th canonical basis vector of $\mathbb R^N$. Hence, $\mathcal J_{\mathbf B}(\bm\Xi;\mathcal B)=2\widetilde{\mathbf X}_{\rm J}^{\top}\widetilde{\mathbf X}_{\rm J}$, exposing the reverse matrix-convex form of $(\overline{\rm C12b})$. Since each perturbation affects a single column or row of the response derivative, its auxiliary copy is restricted to the same sparsity pattern, as
\begin{align}
({\rm C27a})\!:&\dot{\mathbf B}_{i,p,\ell}^{0}(\mathbf I_N-\mathbf e_\ell\mathbf e_\ell^{\top})=\mathbf0,1\leq\ell\leq N,\nonumber\\
({\rm C27b})\!:&(\mathbf I_N-\mathbf e_r\mathbf e_r^{\top})\dot{\mathbf B}_{i,p,N+r}^{0}=\mathbf0,1\leq r\leq N,
\label{eq:B2_derivative_structure}
\end{align}
$\forall i$ and $p\in\mathcal P_\vartheta$. The trace pairing in $\mathcal F_{\ell,\mathbf B}^{\rm o}$ then reduces exactly to an inner product between the length-$N$ vectors as {\footnotesize$\mathbf d_{i,p,\ell}^{\rm F}\triangleq\frac1{\sigma_s} \left\{\begin{smallmatrix} \dot{\mathbf B}_{i,p,\ell}^{0}\mathbf e_\ell, & 1\leq\ell\leq N,\\ (\dot{\mathbf B}_{i,p,\ell}^{0})^{\top}\mathbf e_r, & \ell=N+r \end{smallmatrix}\right.$} and {\footnotesize$\mathbf v_{i,p,\ell}^{\rm F}\triangleq\frac1{\sigma_s} \left\{\begin{smallmatrix} \left[\mathbf e_n^{\top}\mathbf B_{i,p}^{0}\mathbf S_n^\Xi\mathbf e_\ell\right]_{n=1}^{N}, & 1\leq\ell\leq N,\\ (\mathbf e_r^{\top}\mathbf B_{i,p}^{0}\mathbf S_r^\Xi)^{\top}, & \ell=N+r \end{smallmatrix}\right.$}, respectively.

Stacking over $i$ and $p\in\mathcal{P}_\vartheta$ gives
$\mathbf{U}_\ell^{\rm F},\mathbf{V}_\ell^{\rm F}\in\mathbb{C}^{IN\times4}$. With
$\widetilde{\mathbf{P}}_\ell\triangleq\big[\Re\{\mathbf{U}_\ell^{\rm F}+\mathbf{V}_\ell^{\rm F}\}^{\top},
\Im\{\mathbf{U}_\ell^{\rm F}+\mathbf{V}_\ell^{\rm F}\}^{\top}\big]^{\top}$,
$\bar{\mathbf{P}}_\ell\triangleq\big[\Re\{\mathbf{U}_\ell^{\rm F}-\mathbf{V}_\ell^{\rm F}\}^{\top},
\Im\{\mathbf{U}_\ell^{\rm F}-\mathbf{V}_\ell^{\rm F}\}^{\top}\big]^{\top}\in\mathbb{R}^{2IN\times4}$,
$\widetilde{\mathbf{G}}_\ell\triangleq\widetilde{\mathbf{P}}_\ell^{\top}\widetilde{\mathbf{P}}_\ell$, and
$\bar{\mathbf{G}}_\ell\triangleq\bar{\mathbf{P}}_\ell^{\top}\bar{\mathbf{P}}_\ell$,
the sensitivity admits the DC representation
$\mathcal{F}_{\ell,\mathbf{B}}=\widetilde{\mathbf{G}}_\ell-\bar{\mathbf{G}}_\ell$,
such that (C20) is equivalent to
\begin{align}
({\rm C20a})\hspace{-0.5mm}: \mathbf{Y}_\ell+\bar{\mathbf{G}}_\ell\succeq\widetilde{\mathbf{G}}_\ell,\quad
({\rm C20b})\hspace{-0.5mm}: \mathbf{Y}_\ell+\widetilde{\mathbf{G}}_\ell\succeq\bar{\mathbf{G}}_\ell,
\end{align}
which remain nonconvex due to their D.C. structure. %PDD removes the physical-consistency equalities $\mathbf c_2=\mathbf0$ from the explicit const  raint set and incorporates them into the augmented Lagrangian. 
Applying Lemma 2, (C21) is equivalently expressed as
\begin{align}\label{eq:B2_C21_C22}
({\rm C21a})\!: & \mathcal L_s^{\rm U}(\widehat h_{n,k},b_{n,k}^{\rm pl},c_{n,k}^{\rm ph};e_{n,k}^{\rm C21},f_{n,k}^{\rm C21}),\forall n,k, \nonumber \\
({\rm C21b})\!: & \mathcal L_s^{\rm D}(b_{n,k}^{\rm pl},c_{n,k}^{\rm ph};e_{n,k}^{\rm C21},f_{n,k}^{\rm C21}),\forall n,k, 
\end{align}
where $e_{n,k}^{\rm C21},f_{n,k}^{\rm C21}\in\mathbb R_+$ are slack variables. As in Block~1, we penalize the lower-gap conditions $({\rm C21b})$ through
\begin{equation}
\Gamma_{\rm ch}\triangleq\sum_{n\in\mathcal N}\sum_{k\in\mathcal K}\Big[\bar r_s(b_{n,k}^{\rm pl},c_{n,k}^{\rm ph};e_{n,k}^{\rm C21},f_{n,k}^{\rm C21})\Big].
\label{eq:B2_Gamma_ch}
\end{equation}
Under $(\rm C21a)$, $\Gamma_{\rm ch} \ge 0$ with equality enforcing $({\rm C21})$. Let $\bar{\textbf{c}}_2 = \textbf{D}_2\textbf{c}_2$ for fixed $\textbf{D}_2 \bm{\succ 0}$. PDD relaxes $\bar{\textbf{c}}_2 = \bm{0}$ using its associated multiplier $\bm{\lambda}_2^{(p)}$ and penalty parameter $\rho_{\rm P}^{(p)}$, both fixed throughout the inner loop.
\begin{equation}
\begin{aligned}
\mathcal L_2^{(p)} \hspace{-0.5mm}(\bm\chi_2;\bm\chi_{3})\triangleq (\bm\lambda_2^{(p)})^{\top}\overline{\mathbf c}_2(\bm\chi_2,\bm\chi_{3})+\tfrac{\rho_{\rm P}^{(p)} \big\|\overline{\mathbf c}_2(\bm\chi_2,\bm\chi_{3})\big\|_2^2}{2}.
\end{aligned}
\label{eq:B2_AL}
\end{equation}
Therefore, for fixed Block 1 and Block 3, with $\textbf{z}_2 = \{\bm\chi_2, \upsilon_k^{\rm C6},t, f_{n,k}^{\rm C21}, \mathbf A,\mathbf Z_\vartheta,\mathbf Z_{\rm E},\{\mathbf Y_\ell\}_{\ell=1}^{2N}, e_{n,k}^{\rm C21}\}$, the conditional PDD problem for Block 2 is formulated as:
\begin{align}\label{eq:B2_transformed}
&\underset{\substack{\textbf{z}_2}}{\operatorname{minimize}}\quad t+\mathcal L_2^{(p)}(\bm\chi_2;\bm\chi_{3}^{(p,v)}) + \rho_2 \Gamma_{\rm ch} \nonumber \\
\mathrm{s.t.}\hspace{0.3mm} & (\widetilde{\rm C6aa})\hspace{-0.2mm}, (\widetilde{\rm C6ab})\hspace{-0.2mm}, (\overline{\rm C8a})\hspace{-0.2mm},({\rm C8b})\hspace{-0.2mm}, ({\rm C12a})\hspace{-0.2mm}, (\overline{\rm C12b})\hspace{-0.2mm}, ({\rm C20a})\hspace{-0.2mm}, \nonumber \\
&({\rm C20b})\hspace{-0.2mm}, ({\rm C21a})\hspace{-0.2mm}, ({\rm C22c})\hspace{-0.2mm},({\rm C26b})\hspace{-0.2mm}, ({\rm C27a})\hspace{-0.2mm}, ({\rm C27b}) 
\end{align}
Here, $\rho_2 \gg0$ is the penalty factor for Block 2~\cite{yu2021irs}. The remaining nonconvex constraints are $(\widetilde{\rm C6ab})$, $(\overline{\rm C12b})$, $({\rm C20a})$, and $({\rm C20b})$, all of which admit D.C. reformulations. 

Applying MM via first-order Taylor expansions to the above nonconvex terms at the $v_2$-th iteration~\cite{conference} yields
\begin{align}
q_k^{(v_2)}(\widehat{\mathbf h}_k)\triangleq{}& 2\Re\!\left\{ (\widehat{\mathbf h}_k^{(v_2)})^H \mathbf W_k\widehat{\mathbf h}_k \right\} -(\widehat{\mathbf h}_k^{(v_2)})^H \mathbf W_k\widehat{\mathbf h}_k^{(v_2)} \nonumber \\
&-\Gamma_{{\rm min},k}^{\rm Req} \sum_{i\in\mathcal K\setminus\{k\}} \widehat{\mathbf h}_k^H\mathbf W_i\widehat{\mathbf h}_k, \nonumber \\
\widehat\Gamma_{\rm ch}^{(v_2)} \triangleq &\sum_{n,k}\Big[ e_{n,k}^{\rm C21} -2b_{n,k}^{{\rm pl},(v_2)}b_{n,k}^{\rm pl} +(b_{n,k}^{{\rm pl},(v_2)})^2 +f_{n,k}^{\rm C21} \Big] \nonumber \\
&+\sum_{n,k}\Big[-2\Re\!\left\{ (c_{n,k}^{{\rm ph},(v_2)})^*c_{n,k}^{\rm ph} \right\} +|c_{n,k}^{{\rm ph},(v_2)}|^2 \Big], \nonumber \\
\mathcal J_{\mathbf B}^{(v_2)}(\mathcal B) \triangleq{}& 2\Big[ (\widetilde{\mathbf X}_{\rm J}^{(v_2)})^{\top} \widetilde{\mathbf X}_{\rm J} +\widetilde{\mathbf X}_{\rm J}^{\top} \widetilde{\mathbf X}_{\rm J}^{(v_2)} -(\widetilde{\mathbf X}_{\rm J}^{(v_2)})^{\top} \widetilde{\mathbf X}_{\rm J}^{(v_2)} \Big], \nonumber\\
\bar{\mathbf G}_\ell^{(v_2)}\triangleq{}&(\bar{\mathbf P}_\ell^{(v_2)})^{\top}\bar{\mathbf P}_\ell+\bar{\mathbf P}_\ell^{\top}\bar{\mathbf P}_\ell^{(v_2)}-(\bar{\mathbf P}_\ell^{(v_2)})^{\top}\bar{\mathbf P}_\ell^{(v_2)},\nonumber\\
\widetilde{\mathbf G}_\ell^{(v_2)}\triangleq{}&(\widetilde{\mathbf P}_\ell^{(v_2)})^{\top}\widetilde{\mathbf P}_\ell+\widetilde{\mathbf P}_\ell^{\top}\widetilde{\mathbf P}_\ell^{(v_2)}-(\widetilde{\mathbf P}_\ell^{(v_2)})^{\top}\widetilde{\mathbf P}_\ell^{(v_2)}.
\label{eq:B2_G_minorizer}
\end{align}
Substituting the inner approximations in~\eqref{eq:B2_G_minorizer} into the corresponding constraints in~\eqref{eq:B2_transformed} yields their convex subsets, as
\begin{align}
(\widetilde{\widetilde{\rm C6ab}})\!:&\upsilon_k^{\rm C6}\leq q_k^{(v_2)}(\widehat{\mathbf h}_k)-\Gamma_{{\rm min},k}^{\rm Req}\sigma_k^2-\delta_k^{\rm C6}\widetilde\xi_k^2,\forall k, \nonumber\\
(\widetilde{\overline{\rm C12b}})\!:&\mathbf Z_{\rm E}\preceq\mathcal J_{\mathbf B}^{(v_2)}(\mathcal B),
 \nonumber \\
(\widetilde{\rm C20a})\!:&\hspace{-0.5mm}
\left[\begin{smallmatrix}\mathbf Y_\ell+\bar{\mathbf G}_\ell^{(v_2)}&\widetilde{\mathbf P}_\ell^{\top}\\\widetilde{\mathbf P}_\ell&\mathbf I_{2IN}\end{smallmatrix}\right]
\succeq\mathbf0,\ell=1,\ldots,2N,\nonumber\\
(\widetilde{\rm C20b})\!:&
\left[\begin{smallmatrix}\mathbf Y_\ell+\widetilde{\mathbf G}_\ell^{(v_2)}&\bar{\mathbf P}_\ell^{\top}\\\bar{\mathbf P}_\ell&\mathbf I_{2IN}\end{smallmatrix}\right]
\succeq\mathbf0,\ell=1,\ldots,2N, \label{eq:B2_C20_inner}
\end{align}
where $(\widetilde{\widetilde{\rm C6ab}}), (\widetilde{\overline{\rm C12b}}), (\widetilde{\rm C20a}), (\widetilde{\rm C20b}) \Rightarrow (\widetilde{\rm C6ab}), (\overline{\rm C12b})$, $ ({\rm C20a}), ({\rm C20b})$. %These inner approximations preserve a current iterate feasible for the corresponding lifted constraints, whereas $\widehat\Gamma_{\rm ch}^{(v_2)}$ replaces $\Gamma_{\rm ch}$ in the objective.
Hence, the $(v_2+1)$-th Block-2 update is obtained by solving
\begin{align}\label{eq:B2_final}
&\underset{\textbf{z}_2}{\operatorname{minimize}}\quad  t+\mathcal L_2^{(p)}(\bm\chi_2;\bm\chi_{3}^{(p,v)})+\rho_2\widehat\Gamma_{\rm ch}^{(v_2)} \nonumber \\
\mathrm{s.t.}\ & (\widetilde{\rm C6aa})\hspace{-0.2mm}, (\widetilde{\widetilde{\rm C6ab}})\hspace{-0.2mm}, (\overline{\rm C8a})\hspace{-0.2mm}, ({\rm C8b})\hspace{-0.2mm}, ({\rm C12a})\hspace{-0.2mm}, (\widetilde{\overline{\rm C12b}})\hspace{-0.2mm}, (\widetilde{\rm C20a})\hspace{-0.2mm},\nonumber \\
& (\widetilde{\rm C20b})\hspace{-0.2mm}, ({\rm C21a})\hspace{-0.2mm},\ ({\rm C22c})\hspace{-0.2mm},  ({\rm C26b})\hspace{-0.2mm}, ({\rm C27a})\hspace{-0.2mm}, ({\rm C27b}). 
\end{align}
For given fixed quantities and expansion point, \eqref{eq:B2_final} is a convex problem and its solution is suboptimal for problem~\eqref{eq:B2_transformed}.

\begin{algorithm}[t]
\small
\caption{Proposed PDD--BSUM Algorithm}
\label{alg:PDD_BSUM}
\begin{algorithmic}[1]
\Require Fixed $\rho_1,\rho_2\gg0$; $\rho_{\rm P}^{(0)},\eta_0,\epsilon_{\rm tol}>0$; $c_\eta\in(0,1)$, $\gamma_{\rm P}>1$; $p_{\max},v_{\max}$.
\State $p\gets0$, $\bm\lambda_2^{(0)}\gets\mathbf0$; initialize $\mathbf z_1^{(0,0)}$, $\mathbf z_2^{(0,0)}$, and $\bm\chi_3^{(0,0)}$ feasibly, with consistent auxiliary copies.
\Repeat \Comment{Outer PDD}
    \State $v\gets0$, fix $\bm\lambda_2^{(p)},\rho_{\rm P}^{(p)}$.
    \Repeat \Comment{Inner BSUM}
        \State Successively update $\mathbf z_1^{(p,v+1)}$, $\mathbf z_2^{(p,v+1)}$, and $\bm\chi_3^{(p,v+1)}$ by MM ($v_1,v_2,v_3$) on~\eqref{eq:PDD_B1_F}, \eqref{eq:B2_final}, and~\eqref{eq:B3_final}, respectively; $v\gets v+1$.
    \Until{BSUM converges or $v\geq v_{\max}$}
    \If{$\|\overline{\mathbf c}_2\|_\infty\leq\eta_p$}
        \State $\bm\lambda_2^{(p+1)}\gets\bm\lambda_2^{(p)}+\rho_{\rm P}^{(p)}\overline{\mathbf c}_2$, $\rho_{\rm P}^{(p+1)}\gets\rho_{\rm P}^{(p)}$, $\eta_{p+1}\gets c_\eta\eta_p$.
    \Else
        \State $\bm\lambda_2^{(p+1)}\gets\bm\lambda_2^{(p)}$, $\rho_{\rm P}^{(p+1)}\gets\gamma_{\rm P}\rho_{\rm P}^{(p)}$, $\eta_{p+1}\gets\eta_p$.
    \EndIf
    \State $p\gets p+1$.
\Until{$\|\overline{\mathbf c}_2\|_\infty\leq\epsilon_{\rm tol}$ or $p\geq p_{\max}$}
\State Restore binary modes, recompute physical quantities, and solve the fixed-mode, fixed-position restoration.
\end{algorithmic}
\end{algorithm}
\subsection{Inner Block 3: Physical PA-Position Update}
With all other variables fixed at their latest values, the subproblem of Block 3 is:
\begin{align}\label{eq:B3_original}
\underset{\bm\chi_{3}}{\operatorname{minimize}}\quad & t \nonumber \\
\mathrm{s.t.}\quad & ({\rm C1}), ({\rm C2}), ({\rm C22a}), ({\rm C22b}), ({\rm C23a}), ({\rm C23b}), \nonumber \\
&({\rm C24}), ({\rm C25}),  ({\rm C26a}).
\end{align}
With $({\rm C26b})$ fixed by Block 2, the PA feasible intervals are:
\begin{align}
(\widehat{\rm C1})\!:& \xi_n^{\rm Tx}\leq\widehat x_n^{\rm TPA}\leq L-\xi_n^{\rm Tx}, \forall n,  \nonumber \\ 
(\widehat{\rm C2})\!:& \xi_n^{\rm Rx}\leq\widehat x_n^{\rm RPA}\leq L-\xi_n^{\rm Rx}, \forall n,\nonumber \\
({\rm C22d})\!:& r_{n,k}^{\rm L}\leq\widetilde r_{n,k}\leq r_{n,k}^{\rm U}, \forall n, k,
\label{eq:B3_C2}
\end{align}
where $r_{n,k}^{\rm L}$ and $r_{n,k}^{\rm U}$ are the minimum and maximum of $r_{n,k}(x)$ on $[\xi_n^{\rm Tx},L-\xi_n^{\rm Tx}]$, respectively.

%Since the equalities $({\rm C22a})$, $({\rm C22b})$, $({\rm C23b})$, $({\rm C24})$, $({\rm C25})$, and $({\rm C26a})$ enter the AL through $\mathbf c_2$, recall the AL in~\eqref{eq:B2_AL} with PDD replaces $\textbf{c}_2 = \bm{0}$, the penalized-form problem for~\eqref{eq:B3_original} is 
With $t$ fixed and $\mathcal L_3^{(p,v)}(\bm\chi_3)\triangleq\mathcal L_2^{(p)}(\bm\chi_2^{(p,v+1)};\bm\chi_3)$ denoting the AL in~\eqref{eq:B2_AL} at the latest Block-2 iterate, problem~\eqref{eq:B3_original} is recast into a penalized form, as 
% the Block-3 objective for fixed $\bm\chi_2^{(p,v+1)}$ is represented as
% \begin{equation}
% \begin{aligned}
% \mathcal L_3^{(p,v)}(\bm\chi_{3})\triangleq{}& (\bm\lambda_2^{(p)})^{\top}\overline{\mathbf c}_2\!\big(\bm\chi_2^{(p,v+1)},\bm\chi_{3}\big)\\
% &+\tfrac{\rho_{\rm P}^{(p)}}{2}\big\|\overline{\mathbf c}_2\!\big(\bm\chi_2^{(p,v+1)},\bm\chi_{3}\big)\big\|_2^2,
% \end{aligned}
% \label{eq:B3_AL}
% \end{equation}
% where $\overline{\mathbf c}_2=\mathbf D_2\mathbf c_2$ uses the same fixed scaling and component ordering as in Block~2. The Block-3 PDD subproblem is
\begin{equation}
\underset{\bm\chi_{3}}{\operatorname{minimize}} \ \ \mathcal L_3^{(p,v)}(\bm\chi_{3}) \ \rm{s.t.} (\widehat{\rm C1}), (\widehat{\rm C2}), ({\rm C22d}), ({\rm C23a}), 
\label{eq:B3_PDD_problem}
\end{equation}
where its nonlinear consistency residuals make its AL objective generally nonconvex.
Within a regular visibility region, defining $\mathbf g_3^{(v_3)}\triangleq\nabla\mathcal L_3^{(p,v)}(\bm\chi_3^{(v_3)})$ and $\bm\Delta_3\triangleq\bm\chi_3-\bm\chi_3^{(v_3)}$, we obtain the following convex quadratic problem:
\begin{equation}
\begin{aligned}
\underset{\bm\chi_3}{\operatorname{minimize}}\quad & (\mathbf g_3^{(v_3)})^{\top}\bm\Delta_3+\frac{\varrho_3^{(v_3)}}{2}\|\bm\Delta_3\|_2^2\\
\mathrm{s.t.}\quad & (\widehat{\rm C1}),\ (\widehat{\rm C2}),\ ({\rm C22d}),\ ({\rm C23a}),
\end{aligned}
\label{eq:B3_final}
\end{equation}
where $\varrho_3^{(v_3)}>0$ is selected by backtracking~\cite{Kumar2022PDDGP}. Problem~\eqref{eq:B3_final} is convex, and solving it yields a suboptimal solution\footnote{A trial point is accepted only if the visibility pattern remains unchanged and the quadratic surrogate, including its constant term, provides an upper bound on the AL objective at that point~\cite{Kumar2022PDDGP}. %The outer PDD loop updates the multiplier and sets $\eta_{p+1}=c_\eta\eta_p$ if $\|\overline{\mathbf c}_2\|_\infty\leq\eta_p$; otherwise, it sets $\rho_{\rm P}^{(p+1)}=\rho_{\rm P}^{(p)}/c_\eta$, where $c_\eta\in(0,1)$.
} to~\eqref{eq:B3_PDD_problem}. The outer PDD updates follow Algorithm 1; physical consistency is recovered as $||\bar{\textbf{c}}_2||_\infty \rightarrow 0$.
The computational complexity for the proposed PDD method is~\cite{wang20263d, omid2021low}
\begin{align}
\mathcal C_{\rm total}
=\mathcal{O}\big(&T_{\rm P}T_{\rm B}\big[T_1(N^3+KN^2)^3+ T_2(IN^2+NK)^3 \nonumber \\
+&T_3B_3\big(IN^2+NK+N(K+1)^3\big)
\big]\big),
\end{align}
where $T_{\rm P}$ upper-bounds the PDD iterations, $T_{\rm B}$ the BSUM sweeps per PDD iteration, $T_i$ the MM iterations per Block-($i$) update, and $B_3$ the backtracking trials per Block-3 iteration.

\begin{figure}[t]
	\centering
	\includegraphics[width=3.3in]{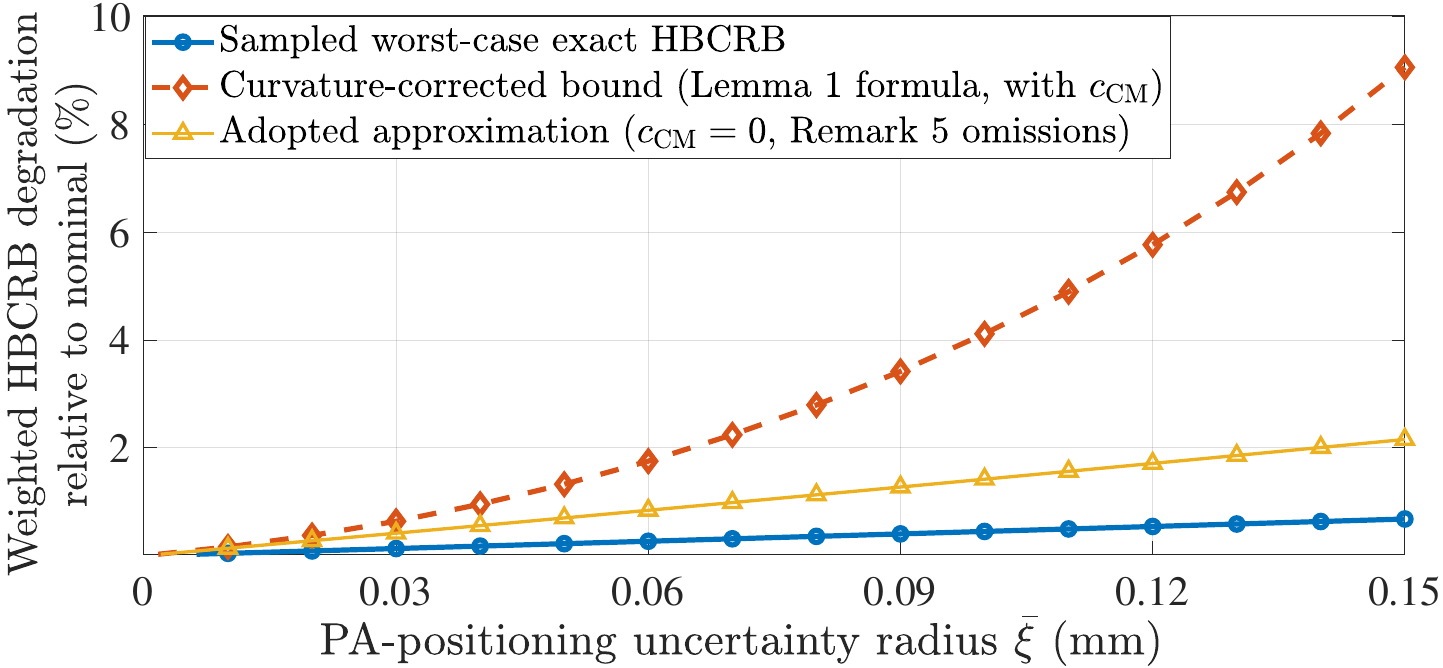}
    \vspace{-0.5em}
	\caption{Weighted HBCRB degradation versus PA-position uncertainty: sampled worst case, empirically calibrated curvature reference, approximation.}
	\label{fig: HBCRB_verification}
	\vspace{-1.3em}
\end{figure}
\section{Simulation Results}
This section evaluates the proposed robust PA-assisted ISAC system through numerical simulations based on the system configuration illustrated in Fig.~1. The simulation results are averaged over multiple realizations of user locations and vehicle-shaped ETs. The users and ET centers are randomly distributed within a $25 \times 25$ ${\rm m}^2$ service area, while the ET orientation, height, and contour parameters vary across realizations. Prior knowledge of the target height and contour parameters is incorporated into the resource-allocation design, with \(\bm{\Pi}_{\kappa}=\hat{\pi}\mathbf{I}_{2Q}\), $\Pi_H = \hat{\pi} = 50$. Unless otherwise stated, the simulation parameters are $f_c=28$ GHz, $Q = 3$, $d = 3$ m, \(N=5\), $P^{\max}=31$ dBm, \(K=2\), \(R_{\min} = R_{\min,k}^{\rm Req}=1.5\,\mathrm{bits/s/Hz}, \forall k\), $\aleph_x=\aleph_y=\aleph_h = 1$, $\aleph_o = 0.2$, and \(\bar{\xi}=0.1\,\mathrm{mm}\) for all PAs. The dielectric waveguides are made of polytetrafluoroethylene (PTFE)~\cite{conference}, with \(\eta_{\mathrm{eff}}=1.42\), \(\epsilon_r=2.1\), and  \(\tan(\delta_e)=2\times10^{-4}\). To begin with, we assess Remark 5 using 10,000 realizations with randomized user and target locations, feasible PA positions, and PA-position errors drawn within the prescribed mechanical uncertainty bounds. We compare (i) the sampled worst-case local HBCRB from (16), (ii) the empirically calibrated curvature-corrected reference based on Lemma 1, and (iii) the adopted first-order approximation. Fig.~\ref{fig: HBCRB_verification} shows the percentage degradation relative to the nominal zero-error case versus the PA-position uncertainty radius. The adopted approximation follows the sampled worst-case trend more closely than the curvature-corrected reference, providing empirical support for its use over the tested uncertainty range. These observations provide empirical support for the accuracy and conservatism of the adopted approximation at the evaluated settings.%Deviations from these default settings are specified in the corresponding figure captions.

For comparison, we evaluate the proposed scheme, denoted by \textit{Proposed}, against the following benchmarks and reference configurations: (i) \textit{ConvPA}, which adopts the same PA deployment and system parameters but employs fixed transmit/receive modes; (ii) \textit{Distributed}, which places $N$ fixed single-antenna BSs at equal angular intervals on a circle of radius $12.5$ m centered in the service area and optimizes digital beamforming and mode selection; (iii), \textit{PurePA}, which allows only PA repositioning without beamforming or mode selection, (iv) \textit{Clustered}, which places $N$ fixed BSs $2.5$ m from the ET over an angular span of $25^\circ$ and optimizes digital beamforming and mode selection; (v) \textit{Point}, which adopts the point-target model in Remark~4 with the horizontal PEB as the metric, to examine the framework’s applicability to targets with negligible spatial extent.

\begin{figure}[t]
    \centering
    \subfigure[3D ET surface.]{
        \includegraphics[width=1.65in]{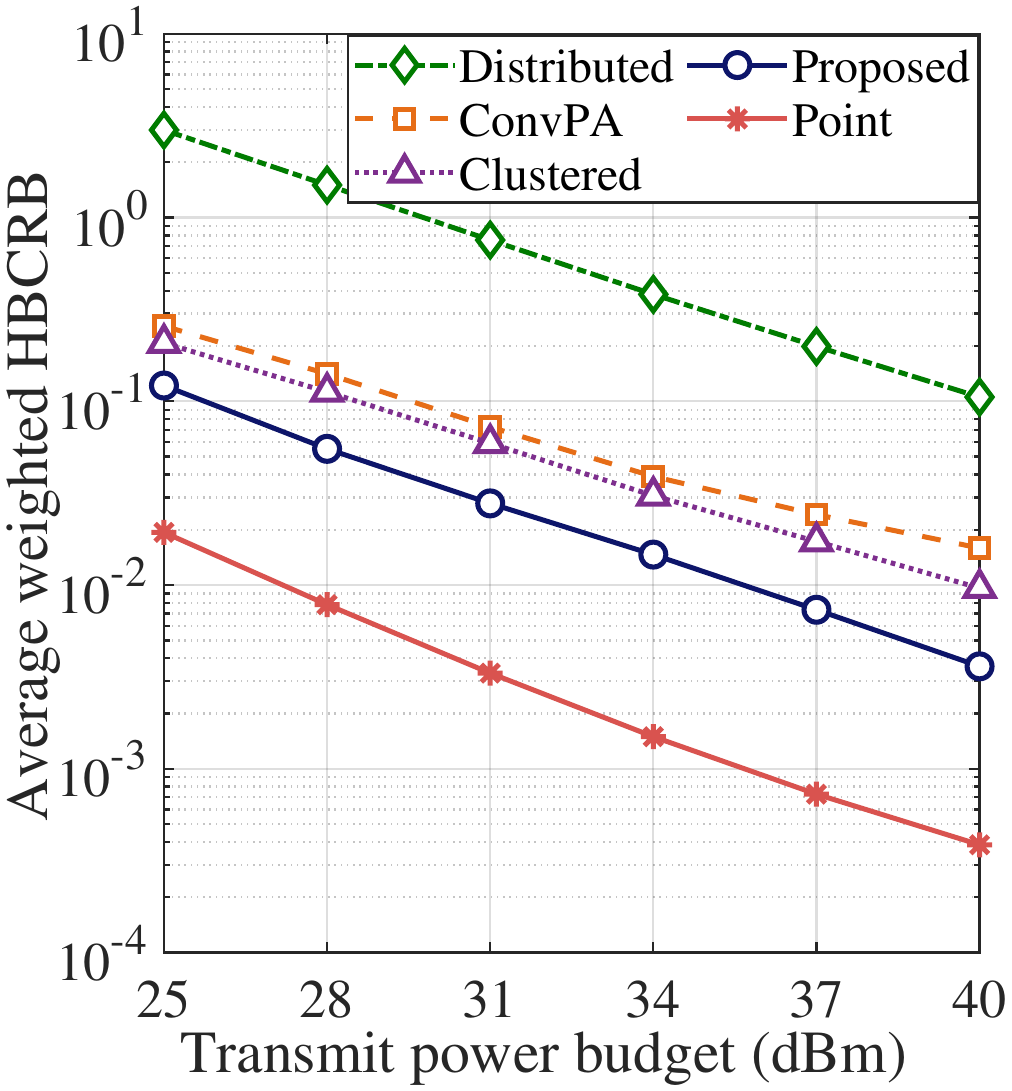}
    }\hspace{-0.8em}
    \subfigure[2D ET contour.]{
        \includegraphics[width=1.65in]{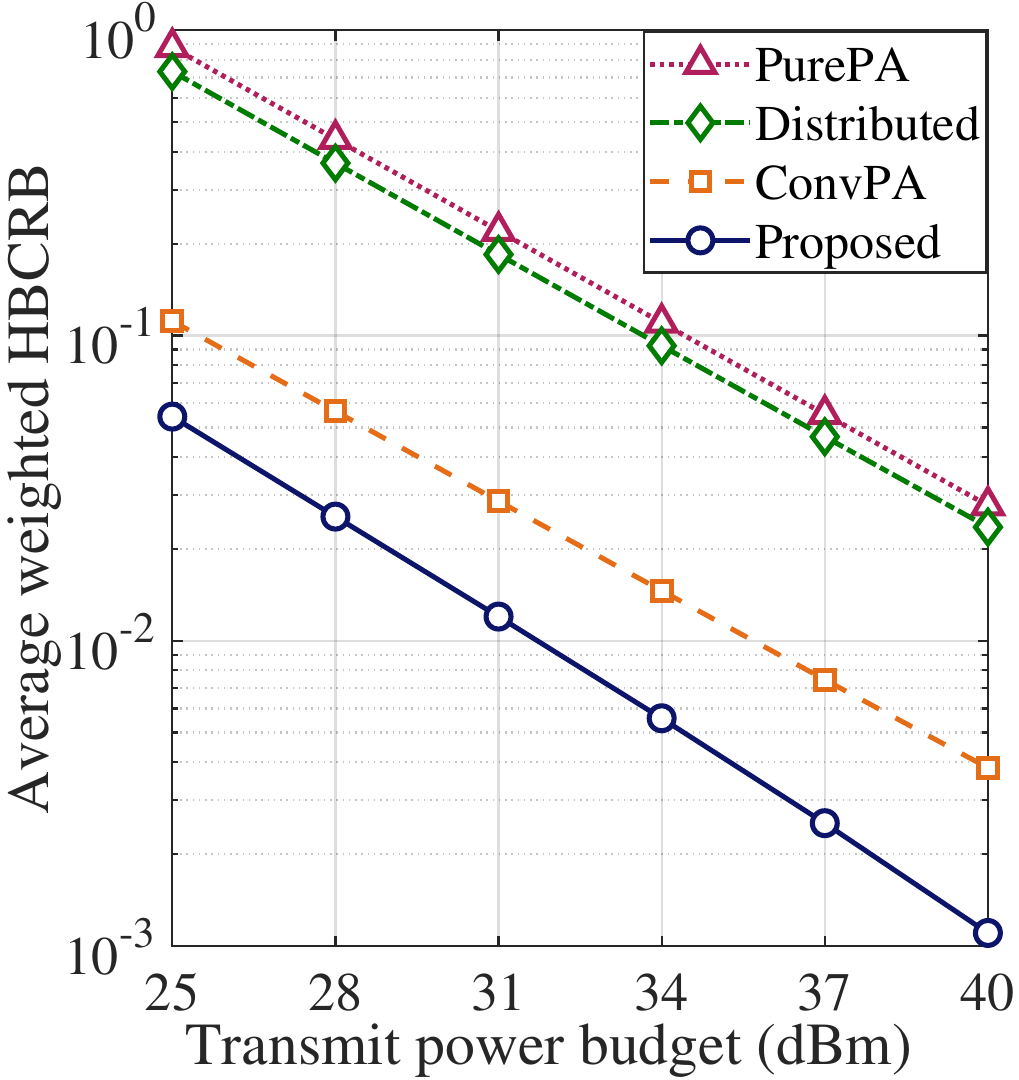}
    }
    \vspace{-0.6em}
    \caption{Average weighted HBCRB versus transmit power budget $P^{\max}$.}
    \label{fig:powerSweep}
    \vspace{-0.5em}
\end{figure}

Fig.~\ref{fig:powerSweep}(a) depicts the average weighted HBCRB versus the transmit power budget $P^{\max}$ for 3D ET sensing. As expected, all HBCRBs decrease with $P^{\max}$, and the proposed scheme achieves the best performance among the ET schemes. The superiority of \textit{Clustered} over the widely spread \textit{Distributed} indicates that the propagation advantage of shorter sensing distances outweighs the benefit of wider angular coverage in this deployment. Interestingly, \textit{Clustered} even outperforms \textit{ConvPA}, whose predetermined modes prevent the PAs nearest the ET from taking their best transmit or receive roles. In contrast, the proposed design balances path gain and angular diversity by jointly optimizing the PA positions, waveguide modes, and transmit covariance, and its gain over \textit{ConvPA} grows with $P^{\max}$. This is because the footprint--height coupling in~\eqref{eq:pose_EFIM} increasingly limits the fixed-geometry baselines once the likelihood information outgrows the priors, whereas the proposed design adapts its transmit--receive partition to balance transmit DoFs and receive diversity as the QoS constraints consume less of $P^{\max}$. In addition, the PT baseline, evaluated via the horizontal PEB, yields a much lower bound by ignoring the target extent, consistent with Remark~4. Fig.~\ref{fig:powerSweep}(b) extends the comparison to 2D contour sensing, where the proposed scheme again performs best and all bounds are lower owing to fewer parameters and no height coupling. Without this coupling, the gap between the proposed scheme and \textit{ConvPA} widens further with $P^{\max}$, indicating that the additional power also yields a more sensing-favorable configuration. Moreover, \textit{PurePA} exhibits the worst performance, showing that digital beamforming remains indispensable for controlling sensing illumination and multiuser interference.

\begin{figure}[t]
\centerline{\includegraphics[width=2.8in]{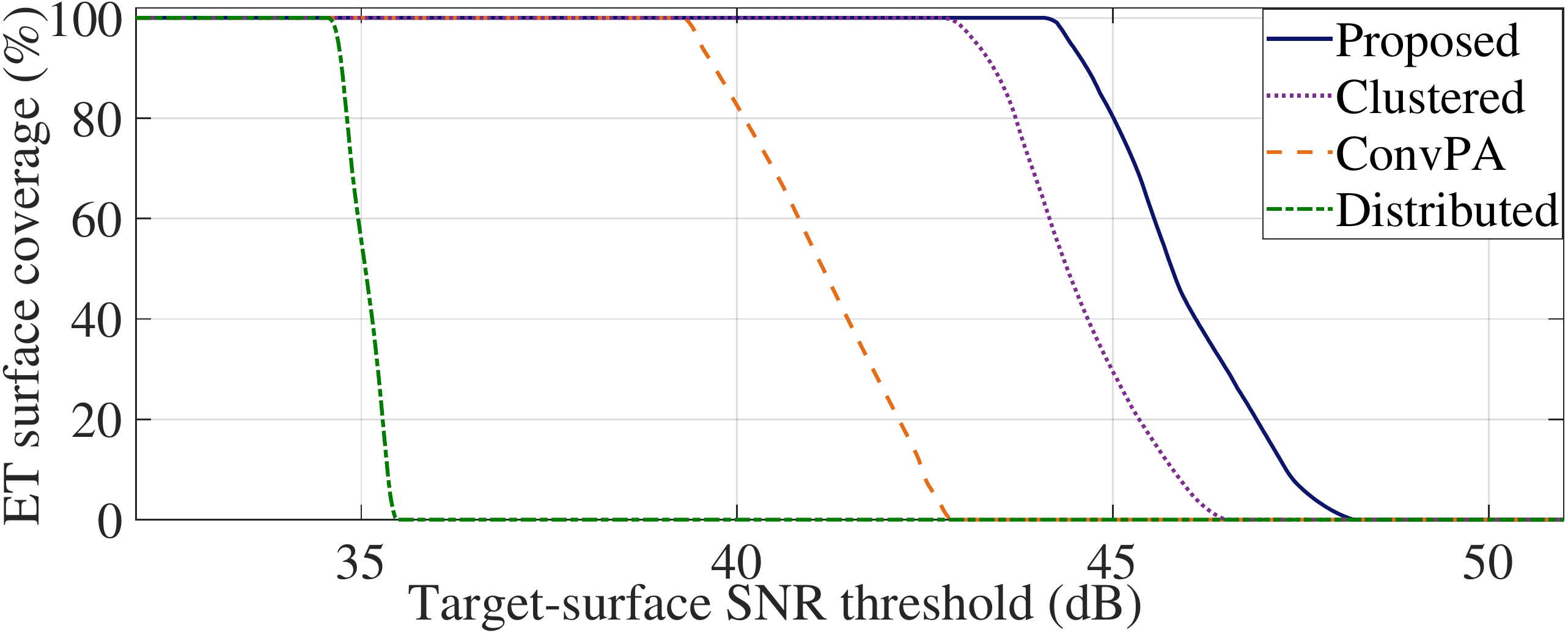}}
\vspace{-0.9em}
\caption{Area-weighted ET surface coverage versus SNR threshold.}
\vspace{-0.8em}
\label{fig:Theo}
\end{figure}
\begin{figure}[t]
    \centering
    \subfigure[Average HBCRB comparison.]{
        \includegraphics[width=1.63in]{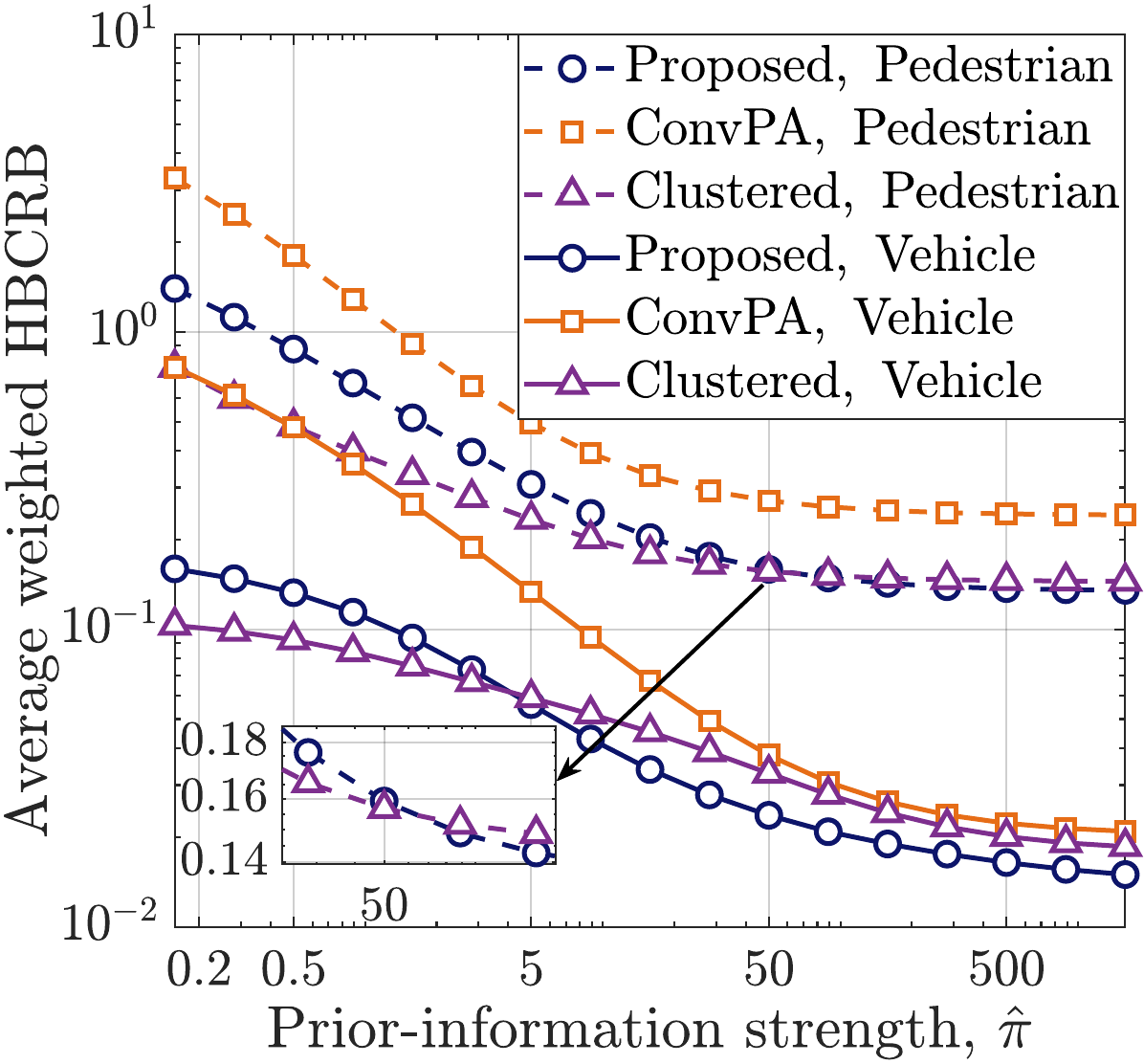}
    }\hspace{-3mm}
    \subfigure[Normalized PASS error bounds.]{
        \includegraphics[width=1.67in]{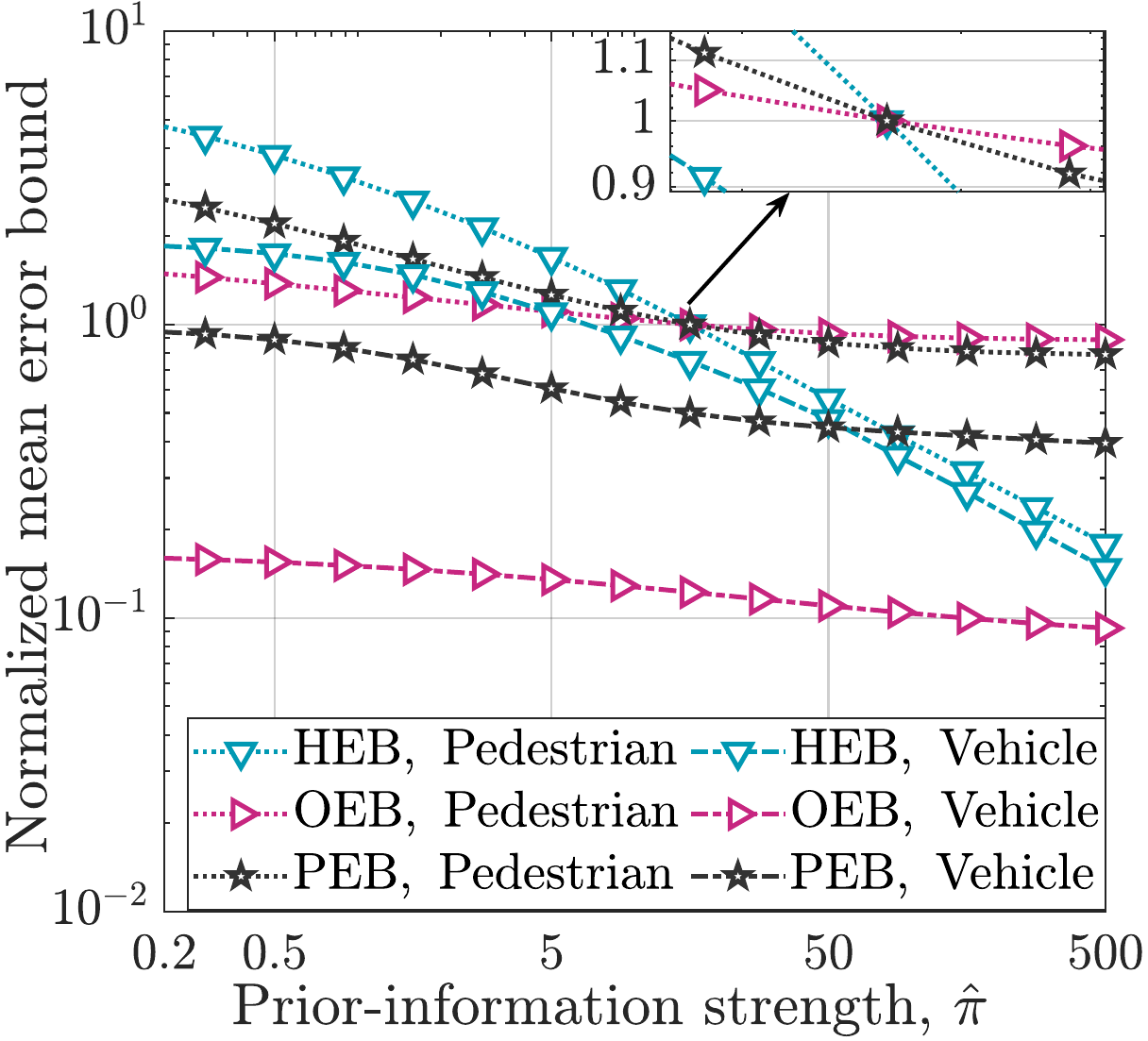}
    }
    \vspace{-0.5em}
    \caption{Effects of ET size and prior-information strength.}
    \label{fig:sizeET}
    \vspace{-1.6em}
\end{figure}
Fig.~\ref{fig:Theo} compares the area-weighted fraction of the ET surface whose target-surface SNR, defined as the incident power normalized by a common reference noise power, exceeds a given threshold. The proposed PASS achieves the highest surface coverage at a given SNR threshold, indicating broadly enhanced illumination. Moreover, the curve shapes distinguish illumination strength from uniformity: the sharp transition of the distributed system indicates relatively uniform illumination at lower SNRs, whereas PASS maintains substantial coverage at higher SNR thresholds. Hence, effective illumination design should balance illumination strength and spatial coverage. Beyond illumination strength, the HBCRB also depends on sensing geometry, echo sensitivity to the unknown parameters, and prior information. 
We therefore examine how ET size and prior-information strength affect the average weighted HBCRB and individual error bounds in Fig.~\ref{fig:sizeET}, which suggests that smaller ETs generally incur higher error bounds, while stronger priors improve estimation accuracy. Fig.~\ref{fig:sizeET}(a) demonstrates that \textit{Clustered} achieves the lowest HBCRB under weak surface priors, consistent with the propagation-gain advantage of its idealized placement $2.5$ m from the ET. 
At small $\hat{\pi}$, the proposed PASS outperforms \textit{ConvPA} because adaptive mode selection enables more favorable sensing paths, but remains limited by propagation loss and PA-position uncertainty. As $\hat{\pi}$ increases, the reduced ambiguity between the surface and ET parameters alleviates the penalty of weak and uncertain echoes, favoring complementary viewing angles. Hence, the PA-based schemes exhibit steeper HBCRB reductions; the proposed PASS eventually surpasses \textit{Clustered}, whereas \textit{ConvPA} only narrows the gap, as its fixed-mode geometric gains cannot fully offset the residual propagation and uncertainty penalties.
Fig.~\ref{fig:sizeET}(b) further shows that the normalized HEB is most sensitive to prior strength and the OEB least sensitive. This highlights the importance of surface knowledge for height estimation, an additional requirement of 3D surface sensing beyond the 2D contour sensing considered in Fig.~\ref{fig:powerSweep}.

\begin{figure*}[t]
\centering
\includegraphics[width=0.95\textwidth]{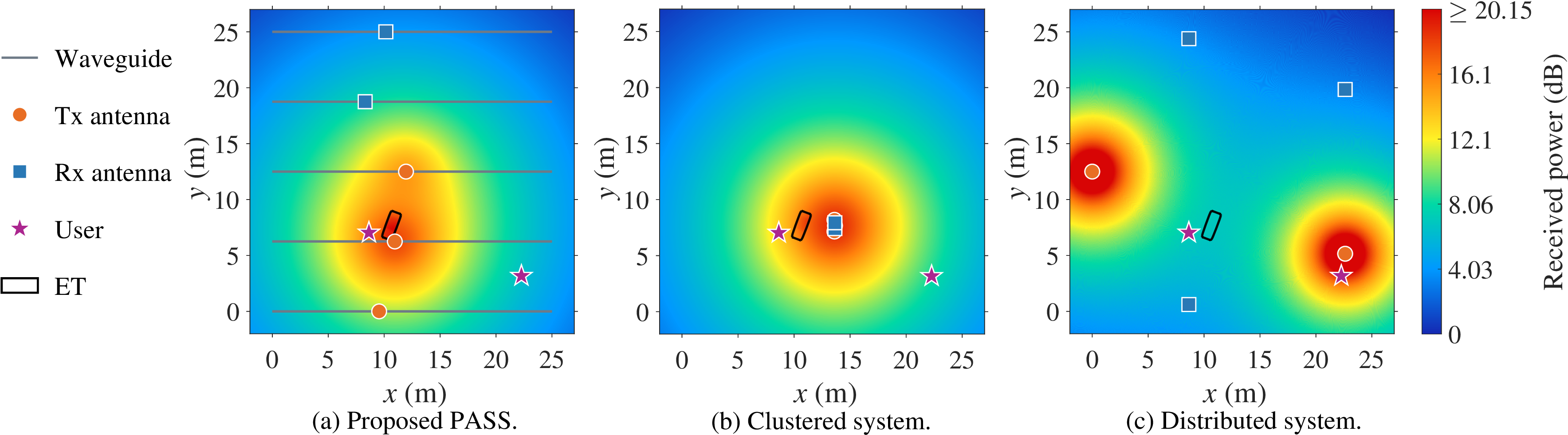}
\vspace{-0.5em}
\caption{A representative snapshot of received-power maps with a common reference among different antenna settings.}
\vspace{-0.8em}
\label{fig:Heatmap}
\end{figure*}
To illustrate the benefits of the proposed waveguide-mode-selection PASS design, Fig.~\ref{fig:Heatmap} depicts a representative antenna deployment and the corresponding spatial received-power distribution. As observed, the proposed PASS positions the TPAs near the ET and thereby concentrates the illumination on the target, while the RPAs are activated on distinct waveguides to observe the ET from complementary angles. In contrast, the power peaks of the distributed system are confined to the vicinity of its fixed transmitters, such that the ET suffers from severe path loss despite the spatially diverse viewing angles. By comparison, although the clustered system experiences the lowest path loss, its co-located transmit and receive antennas observe the ET from nearly identical directions, yielding similar bistatic sensitivity directions and thus an ill-conditioned EFIM. Consequently, the proposed PASS achieves an HBCRB of $0.0257$, i.e., $41.4\%$ lower and $91.8\%$ lower than those achieved by the clustered ($0.0438$) and distributed ($0.3147$) systems, respectively. These results reveal a fundamental trade-off between proximity and viewing diversity, which PASS resolves through its reconfigurability, cf.~Remark~3.

\begin{figure}[t]
\centerline{\includegraphics[width=3.1in]{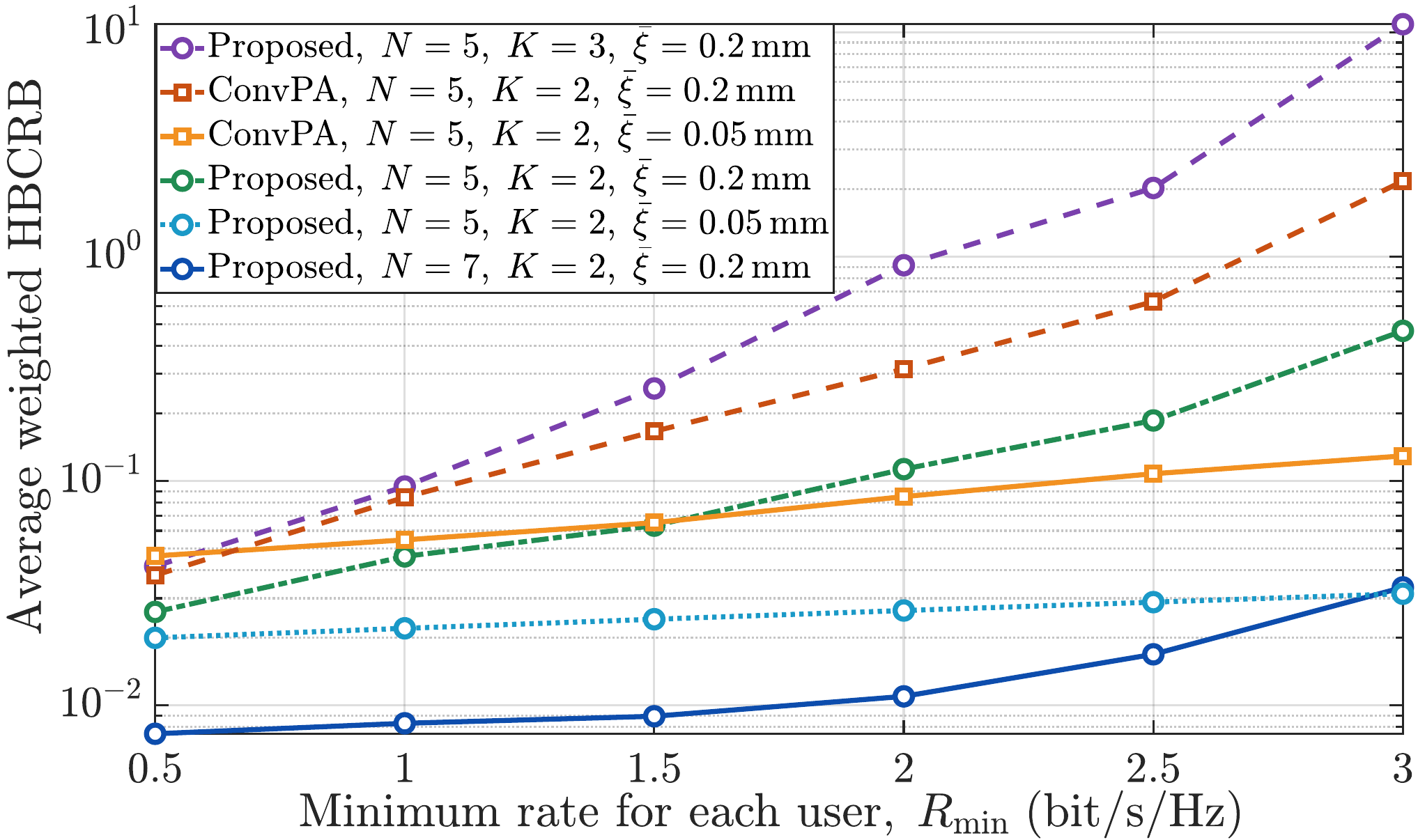}}
\vspace{-0.5em}
\caption{Average HBCRB versus the minimum per-user rate $R_{\min}$.}
\vspace{-1em}
\label{fig:TradeO}
\end{figure}
Fig.~\ref{fig:TradeO} depicts the average HBCRB versus the minimum per-user rate $R_{\min}$. As observed, the HBCRB increases with $R_{\min}$, since more stringent QoS constraints divert power and waveguides from target illumination. For $\bar\xi=0.2$~mm, this degradation becomes more pronounced at higher rates, because the worst-case CSI penalty in $({\rm C6})$ grows with both $\Gamma^{\rm Req}_{\min,k}$ and $\widetilde\xi_k$. It is most pronounced for $K=3$, where at least three of the five waveguides must transmit and, since each PA serves all users, no PA position can favor every user, leaving stronger multiuser interference to be suppressed with few spatial DoFs. Increasing $N$ to $7$ relieves this waveguide budget by offering more PAs to approach individual users and more spatial DoFs to suppress interference while retaining RWGs for sensing, which reduces the HBCRB by up to an order of magnitude. Moreover, with $\bar\xi=0.05$~mm, both the proposed design and \textit{ConvPA} become nearly insensitive to $R_{\min}$, consistent with the approximately quadratic dependence of $\widetilde\xi_k^2$ on the positioning-error bound, cf. Remark~1. In contrast, for $\bar\xi=0.2$~mm, the gain of the proposed design over \textit{ConvPA} grows with $R_{\min}$, and two additional waveguides nearly offset the four-fold larger positioning error at $R_{\min}=3$~bits/s/Hz, indicating that joint mode--position adaptation and additional waveguides effectively mitigate the impact of PA-position errors.

\section{Conclusion}
In this paper, we investigated a mode-selectable PASS-assisted ISAC system for 3D ET sensing, derived an HBCRB to characterize the ET estimation accuracy, and developed a geometry-aware CSI error bound to account for mechanical PA-position uncertainty. Based on these results, we jointly optimized the waveguide modes, transmit beamforming, sensing covariance matrix, and PA positions to minimize the worst-case weighted HBCRB subject to robust QoS constraints.
We efficiently addressed the resulting highly nonconvex problem by adopting a PDD-based algorithm combined with BSUM, MM, and the S-procedure. Simulation results demonstrated that the proposed design substantially outperforms conventional PASS and distributed antenna systems. In particular, adaptive waveguide mode selection and PA positioning simultaneously reduce path loss and establish complementary viewing angles, while angular diversity becomes increasingly beneficial as prior knowledge of the ET surface improves.

%%%%%%%%%%%%%%%%%%%%%%%%%%%%%%%%%%%%%%%%%%%%%%%%%%%%%%%%%%%%%%%%% Appendix %%%%%%%%%%%%%%%%%%%% %%%%%%%%%%%%%%%%%%%%%%%%%%%%%%%%%%%%%%%%%%%%%%
\appendices
\refstepcounter{section}
\section*{Appendix~\thesection: Proof of Lemma 1}
For any feasible $\bm{\chi}$ and $\bm{\Psi}\in\mathcal{U}$, the EFIM’s second-order Taylor expansion around $\bm{\Psi}=\mathbf{0}$ with integral remainder gives
\begin{align}\label{eq:taylor_expansion_lb}
\mathbf{J}_{\bm{\vartheta}}^{\rm F}(\bm{\chi},\bm{\Psi})
=
\mathbf{J}_{\bm{\vartheta}}^{\rm F}(\bm{\chi},\mathbf{0})
+
\sum_{\ell=1}^{2N}\Psi_\ell\mathbf{F}_\ell(\bm{\chi})
+
\mathbf{R}_2(\bm{\chi},\bm{\Psi}),
\end{align}
where $\mathbf{R}_2(\bm{\chi},\bm{\Psi})=\sum_{\ell,s}\Psi_\ell\Psi_s\int_0^1(1-\zeta)\partial^2\mathbf{J}_{\bm{\vartheta}}^{\rm F}(\bm{\chi},\zeta\bm{\Psi})/\partial\Psi_\ell\partial\Psi_s\,d\zeta$. Since $|\Psi_\ell|\le\bar\xi_\ell$ and $\mathbf{Y}_\ell\succeq\pm\mathbf{F}_\ell$, we have $\bar\xi_\ell\mathbf{Y}_\ell+\Psi_\ell\mathbf{F}_\ell=\tfrac{\bar\xi_\ell+\Psi_\ell}{2}(\mathbf{Y}_\ell+\mathbf{F}_\ell)+\tfrac{\bar\xi_\ell-\Psi_\ell}{2}(\mathbf{Y}_\ell-\mathbf{F}_\ell)\succeq\mathbf{0}$. The Hessian bounds in Lemma~1 give $\|\mathbf{R}_2(\bm{\chi},\bm{\Psi})\|_2 \le\tfrac{1}{2}\sum_{\ell,s}\bar\xi_\ell\bar\xi_s\bar{h}_{\ell,s} =c_{\rm CM}$. Since $\mathbf{R}_2$ is symmetric, substituting these bounds into \eqref{eq:taylor_expansion_lb} yields $\mathbf{J}_{\bm{\vartheta}}^{\rm F}(\bm{\chi},\bm{\Psi}) \succeq\mathbf{J}_{\rm lb}(\bm{\chi})$ uniformly over $\mathcal{U}$. Adding ${\rm blkdiag}\!\left(\mathbf{0}_4, \mathbf{J}_{\bm{\vartheta}}^{\rm F}(\bm{\chi},\bm{\Psi}) -\mathbf{J}_{\rm lb}(\bm{\chi})\right)\succeq\mathbf{0}$ to the LMI in \eqref{eq:robust_lmi_taylor} replaces its lower-right block by $\mathbf{J}_{\bm{\vartheta}}^{\rm F}(\bm{\chi},\bm{\Psi})$. On the stated regular sensing domain, its Schur complement yields
\begin{align}\label{eq:final_chain_taylor}
C_{\bm{\vartheta}}^{\rm E}(\bm{\chi},\bm{\Psi}) \le {\rm Tr}(\mathbf{A}) \le t, \forall\bm{\Psi}\in\mathcal{U}.
\end{align}
Taking the supremum over $\bm{\Psi}\in\mathcal{U}$ completes the proof.

\section*{Appendix B: Proof of Theorem 1}
The problem in~\eqref{eq:PDD_B1_F} is convex and satisfies Slater's condition~\cite{yu2021irs}, and the proof follows~\cite[Theorem~1]{wu2025globally}. Strong duality holds and its Lagrangian is
\begin{align}
\mathcal L=&\sum\nolimits_{k}{\rm Tr}(\mathbf W_k)+{\rm Tr}\Big(\boldsymbol\Lambda\Big(\sum\nolimits_{k}\mathbf W_k-\mathbf R_x^\star\Big)\Big)\nonumber\\
&-\sum\nolimits_{k}\big({\rm Tr}(\mathbf Y_k\mathbf W_k)+{\rm Tr}(\mathbf D_k\mathbf S_k)\big),
\end{align}
where $\mathbf S_k\triangleq\mathbf P_k+\mathbf U_k^H\overline{\mathbf W}_k\mathbf U_k\succeq\mathbf 0$ denotes (C6a) with $\mathbf P_k\triangleq{\rm blkdiag}(\delta_k\mathbf I_N,-\delta_k\widetilde\xi_k^2-\Gamma^{\rm Req}_{\min,k}\sigma_k^2)$, $\mathbf U_k\triangleq[\mathbf I_N,\hat{\mathbf h}_k]$, and $\overline{\mathbf W}_k\triangleq\mathbf W_k-\Gamma^{\rm Req}_{\min,k}\sum_{i\neq k}\mathbf W_i$, and $\boldsymbol\Lambda$, $\mathbf Y_k$, and $\mathbf D_k$ are the optimal Lagrangian multipliers of $\sum_k\mathbf W_k\preceq\mathbf R_x^\star$, $\mathbf W_k\succeq\mathbf 0$, and (C6a), respectively. In the Karush--Kuhn--Tucker (KKT) conditions of~\eqref{eq:PDD_B1_F}, ignoring the rank-one and binary constraints, the stationarity condition $\nabla_{\mathbf W_k}\mathcal L=\mathbf 0$ yields $\mathbf Y_k=\mathbf B_k-\mathbf U_k\mathbf D_k\mathbf U_k^H$, where $\mathbf B_k\triangleq\mathbf I_N+\boldsymbol\Lambda+\sum_{i\neq k}\Gamma^{\rm Req}_{\min,i}\mathbf U_i\mathbf D_i\mathbf U_i^H\succeq\mathbf I_N$. Then, the complementary slackness $\mathbf Y_k\mathbf W_k^\star=\mathbf 0$ gives $\mathbf B_k\mathbf W_k^\star=\mathbf U_k\mathbf D_k\mathbf U_k^H\mathbf W_k^\star$, i.e., ${\rm Rank}(\mathbf W_k^\star)\leq{\rm Rank}(\mathbf U_k\mathbf D_k\mathbf U_k^H)$ since $\mathbf B_k$ is full-rank. Moreover, pre- and post-multiplying $\mathbf D_k\mathbf S_k^\star=\mathbf 0$ by $\mathbf U_k$ and $[\mathbf I_N,\mathbf 0]^T$, respectively, and using $\mathbf U_k[\mathbf I_N,\mathbf 0]^T=\mathbf I_N$ and $\mathbf P_k[\mathbf I_N,\mathbf 0]^T=\delta_k\mathbf U_k^H-[\mathbf 0,\delta_k\hat{\mathbf h}_k]^H$ yield
\begin{equation}
\mathbf U_k\mathbf D_k\mathbf U_k^H(\delta_k^\star\mathbf I_N+\overline{\mathbf W}_k^\star)=\mathbf U_k\mathbf D_k[\mathbf 0,\delta_k^\star\hat{\mathbf h}_k]^H.
\label{eq:appB_cs}
\end{equation}
By (C6a), $\delta_k^\star\mathbf I_N+\overline{\mathbf W}_k^\star\succeq\mathbf 0$, which is non-singular~\cite{wu2025globally}. 
%To further prove the non-singularity, we set $\delta_k^\star$ as the multiplier $\nu_k$ of $\|\Delta\mathbf h_k\|_2^2\leq\widetilde\xi_k^2$ in the worst-case problem of (C6) without loss of optimality, as it maximizes the margin of (C6a)~\cite{hu2021robust}. Since $\Gamma^{\rm Req}_{\min,k}\sigma_k^2>0$, the worst-case CSI error lies on the boundary, such that $\nu_k=\|\overline{\mathbf W}_k^\star\mathbf h_k^{\rm wc}\|_2/\widetilde\xi_k$ and, by Cauchy--Schwarz and Theorem~1,
% \begin{equation}
% \nu_k\geq\tfrac{\Gamma^{\rm Req}_{\min,k}\sigma_k^2}{\widetilde\xi_k(\|\hat{\mathbf h}_k\|_2+\widetilde\xi_k)}>\Gamma^{\rm Req}_{\min,k}\lambda_{\max}\Big(\sum\nolimits_{i\neq k}\mathbf W_i^\star\Big).
% \label{eq:appB_nu}
% \end{equation}
% Hence, $\delta_k^\star\mathbf I_N+\overline{\mathbf W}_k^\star\succeq\delta_k^\star\mathbf I_N-\Gamma^{\rm Req}_{\min,k}\sum_{i\neq k}\mathbf W_i^\star\succ\mathbf 0$ is non-singular. 
Since multiplication by a non-singular matrix does not alter the rank, \eqref{eq:appB_cs} yields ${\rm Rank}(\mathbf W_k^\star)\leq{\rm Rank}(\mathbf U_k\mathbf D_k\mathbf U_k^H)={\rm Rank}(\mathbf U_k\mathbf D_k[\mathbf 0,\delta_k^\star\hat{\mathbf h}_k]^H)\leq1$, i.e., ${\rm Rank}(\mathbf W_k^\star)=1$ as $\mathbf W_k^\star\neq\mathbf 0$. This completes the proof of Theorem 1. \hfill$\square$
%%%%%%%%%%%%%%%%%%%%%%%%%%%%%%%%%%%%%%%%%%%%%%%%%%%%%%%%%%%%%%%%%%%%%%%%%%%%%%%%%%%%%%%%%%%%%%%%%%%%%%%%%%%%%%%%%%%%%%%%%%%%%%%%%%%%%%%%%%%%%%%%%%%%%%%%%%%%%%%%%%%%

% \bibliographystyle{IEEEtran}
% \bibliography{references}

\end{document}